\documentclass[12pt]{article}
\usepackage{amsmath, amssymb, color}
\usepackage{geometry}
\usepackage{subcaption}
\usepackage[colorlinks=true,
            linkcolor=blue,
            citecolor=blue,
            urlcolor=blue]{hyperref}
   
\usepackage[font=small,labelfont=bf]{caption}
\usepackage{graphicx} 
\usepackage{float}
\usepackage{overpic}
\usepackage{amsthm}
\usepackage{placeins}

\newtheorem*{lemma}{Lemma}
\newtheorem{theorem}{Theorem}
\usepackage{authblk}

\date{}

\title{Traveling Wave Analysis of a Data-Informed Model of Tumor Invasion with Cell-Cell Interaction Mediated Phenotypic Switching}
\author[1]{Mubasher Rashid\thanks{Corresponding Author: mubasherrashid@gmail.com}}
\author[2]{Sabira Ali}
\author[3]{B V Rathish Kumar}
\author[4]{Gopinath Sadhu}
\author[4]{Mohit Kumar Jolly}
\affil[1]{\small Department of Mathematics, SRM Institute of Science and Technology, Chennai, India.}
\affil[2]{\small Department of Mathematics, Kashmir University, Srinagar, India.}
\affil[4]{\small Department of Bioengineering, Indian Institute of Science, Bengaluru, India.}

\begin{document}

\maketitle
\begin{abstract}
Understanding how phenotypic heterogeneity and cellular plasticity regulate tumor invasion is essential for characterizing the spatiotemporal dynamics of cancer progression. Here, we develop a three-phenotype reaction–diffusion model of tumor invasion within the go-or-grow framework supported by time-course single-cell RNA sequencing data from lung, prostate, and ovarian cancer cell lines. Numerical simulations of the spatial model reveal phenotype-specific traveling-wave profiles. We derive analytical expressions for the minimum invasion speed under three distinct phenotypic-switching regimes and demonstrate close agreement with numerical estimates. Our analysis further reveals that the directionality of phenotypic transitions can substantially alter invasion speed, highlighting the importance of cellular plasticity beyond migratory capacity alone. Finally, using approximate solution of traveling-wave system, we show that the spatial transition from normal tissue ahead of the invasion front to an established tumor region behind it can be explained through a heteroclinic connection between the tumor-free and tumor-associated states. Collectively, our findings provide insights into how phenotypic heterogeneity driven by cell–cell interactions shape tumor invasion and highlight phenotypic plasticity as an important determinant of cancer-cell invasion dynamics. \\



\end{abstract}

\section{Introduction}
Solid tumors comprise transcriptionally heterogeneous cell populations with characteristics that sustain tumor proliferation, besides contributing to local invasion, therapeutic failure, resistance, relapse, and metastatic dissemination \cite{tumorhetro-1, tumorhetro-2, tumorhetro-3}. Cancer cells are not locked into these phenotypic states forever. Rather, they dynamically switch their phenotypes in response to different microenvironmental cues \cite{phenoplast-1, phenoplast-2, phenoplast-3}. Epithelial–mesenchymal transition (EMT) is a prominent example of such plasticity, involving transitions between epithelial and mesenchymal states, often through intermediate phenotypes, and is attributed to cancer invasion and metastasis \cite{EMT-1, EMT-2, emt-3}. 

Mathematical models based on the go-or-grow hypothesis, where tumor cells are assumed to either proliferate (grow) or migrate (grow), provide a useful framework for understanding the influence of phenotypic switching in invasion dynamics of cancers \cite{go-or-grow_review}. In particular, Fisher–KPP-type reaction–diffusion models have been widely used to investigate the formation and propagation of tumor invasion fronts through traveling-wave analysis \cite{go-or-grow_RBaker, go-or-grow_siam, Fisher-KPP, tumorhetro&spatialdata-informed-model}. Most recent go-or-grow models of cancer invasion consider only two principal phenotypes representing proliferative and migratory cell states \cite{go-or-grow_RBaker, go-or-grow_Aisha, go-or-grow_helen}. Transitions between these states are typically assumed to occur spontaneously in response to environmental factors, such as hypoxia, growth factor signaling, and extracellular matrix cues \cite{riemann2019extracellular,yttersian2017oxygen, ECM-gopi}. However, experimental studies have shown that the phenotypic transition is regulated not only by cell-autonomous mechanisms and environmental signals but also by interactions between neighboring cells \cite{CC-inter-1, CC-inter-2, CC-inter-3, CC-inter-4}. Consequently, the dynamics of a particular phenotype may depend on the abundance and composition of neighboring populations. Such interactions provide a mechanism through which phenotypic heterogeneity can influence collective tumor behavior. Despite increasing experimental evidence for intermediate phenotypes and interaction-mediated cellular plasticity \cite{CC-inter-2, emt-3}, their combined contribution to the spatial dynamics of tumor invasion remains insufficiently understood. In particular, how transitions driven by cell-cell interaction between multiple phenotypic populations influence the propagation of an advancing tumor front remains an important question.

To address this gap, we develop a three-phenotype reaction–diffusion model of cancer invasion in which proliferative, intermediate, and migratory cells reversibly switch their phenotypes spontaneously and due to cell–cell interactions. We calibrate the spatially homogeneous model using time-course single-cell RNA sequencing data from lung, prostate, and ovarian cancers. These data provide experimental support for the three-phenotype framework and enable estimation of the model's kinetic parameters. Next, we investigate the traveling-wave solution of the spatially extended model. Numerical simulations reveal traveling-wave profiles in all three populations, with distinct spatial distributions across the invasion front. Using a linear stability analysis at the leading edge, we derive analytical expressions for the minimum wave speed under three distinct phenotypic-switching regimes. These predictions agree closely with numerically estimated invasion speeds and highlight substantial influence of phenotypic-switching dynamics, alongside migratory-cell diffusivity, on tumor-front propagation. Finally, we examine an approximate traveling-wave system to investigate the connection between the tumor-free and tumor-associated states. Through the establishment of a heteroclinic trajectory connecting these states, we explain tumor invasion as a transition from normal tissue ahead of the invasion front to the tumor-associated region behind it.

Our work, apart from extending the Go-or-Grow modeling formalism, highlights crucial role of cell-cell interaction mediated phenotypic transitions in invasion dynamics. This perspective has implications in developing a more mechanistic understanding of the relationship between phenotypic plasticity and spatial progression of solid tumors.

\section{The Mathematical Model}
We consider a phenotypically heterogeneous tumor composed of proliferative (\(P)\), intermediate \((I)\), and migratory \((M)\) cells whose densities at position \(\textbf x\) and time \(t\), with \( (\textbf x,t) \in \mathbb R^d \times [0, +\infty) \), are \( P(\textbf x,t), I(\textbf x,t), \text{and}\, M(\textbf x,t) \), respectively. We assume that proliferative cells undergo logistic growth which is limited by the total tumor-cell-density \(N\), and switch to intermediate phenotype either spontaneously, at a rate \(\alpha\) or due to interactions with intermediate cells, at a rate \(K_1\). On the other hand, intermediate cells can spontaneously transition to either the proliferative or migratory phenotype at a total rate \(\beta\) with probabilities \(\lambda\) and \((1-\lambda)\), respectively. Intermediate cells can also transition to migratory phenotype through interactions with migratory cells, at rate \(K_2\). Finally, migratory cells can spontaneously switch to intermediate phenotype with transition rate \(\gamma\), and can also move via linear diffusion at a rate \(D\). Such reversible transitions among multiple phenotypic states are consistent with the phenotypic plasticity observed in epithelial cancers, where epithelial cells can occupy and transition between multiple intermediate states along the epithelial–mesenchymal spectrum before acquiring a fully migratory phenotype. Under these assumptions, the evolution of the three phenotypic populations is described by the following reaction–diffusion system,

\begin{equation}\label{sys1}
\begin{aligned}
\frac{\partial P}{\partial t}
&=
aP\left(1-\frac{N}{K}\right)
-
\left(\alpha+ K_1 I\right)P + \lambda \beta I,
\\[1ex]
\frac{\partial I}{\partial t}
&=
\left(\alpha+ K_1 I\right)P
-
\left(\beta+ K_2 M\right) I + \gamma M,
\\[1ex]
\frac{\partial M}{\partial t}
&=
D\nabla^2 M
+
\left[\left(1- \lambda \right)\beta + K_2 M\right]I
-
\gamma M.
\end{aligned}
\end{equation}

\noindent Assuming the spatial domain to be infinite, we impose zero-flux boundary conditions, \( \nabla P(x,t)=\nabla I(x,t)=\nabla M(x,t)=0 \text{ as } |x|\to\infty\), to ensure no net movement of cells at the boundary. Also, the appropriate initial condition is one that has a finite density of all cell populations and compact support, that is, \( \exists \, R_0<\infty \) such that \(P(x,0)=I(x,0)=M(x,0)=0 \, \text{ for }  |x|>R_0\). 

The model (\ref{sys1}) can be viewed as an extension of the widely studied go-or-grow models of highly invasive cancers, such as glioblastoma. These models typically assume that cancer cells exhibit either proliferative or migratory phenotype, with phenotypic-switching governed by density-dependent or hypoxia-dependent mechanisms. Our model, however, differs from this framework not merely due to the incorporation of an intermediate phenotype, but more importantly due to the explicit inclusion of both spontaneous and cell–cell interaction-mediated phenotypic transitions. This formulism is motivated by experimental evidence suggesting that phenotypic transition can be driven by both cell-autonomous mechanisms as well as interactions between different cell types in a tumor \cite{CC-inter-2, CC-inter-4}.  

\section{ Temporal model calibration with experimental data}
\subsection{Constructing time course trajectories}
\begin{figure}[H]
    \centering

    \begin{subfigure}{0.28\columnwidth}
        \centering
        \begin{overpic}[width=\linewidth]{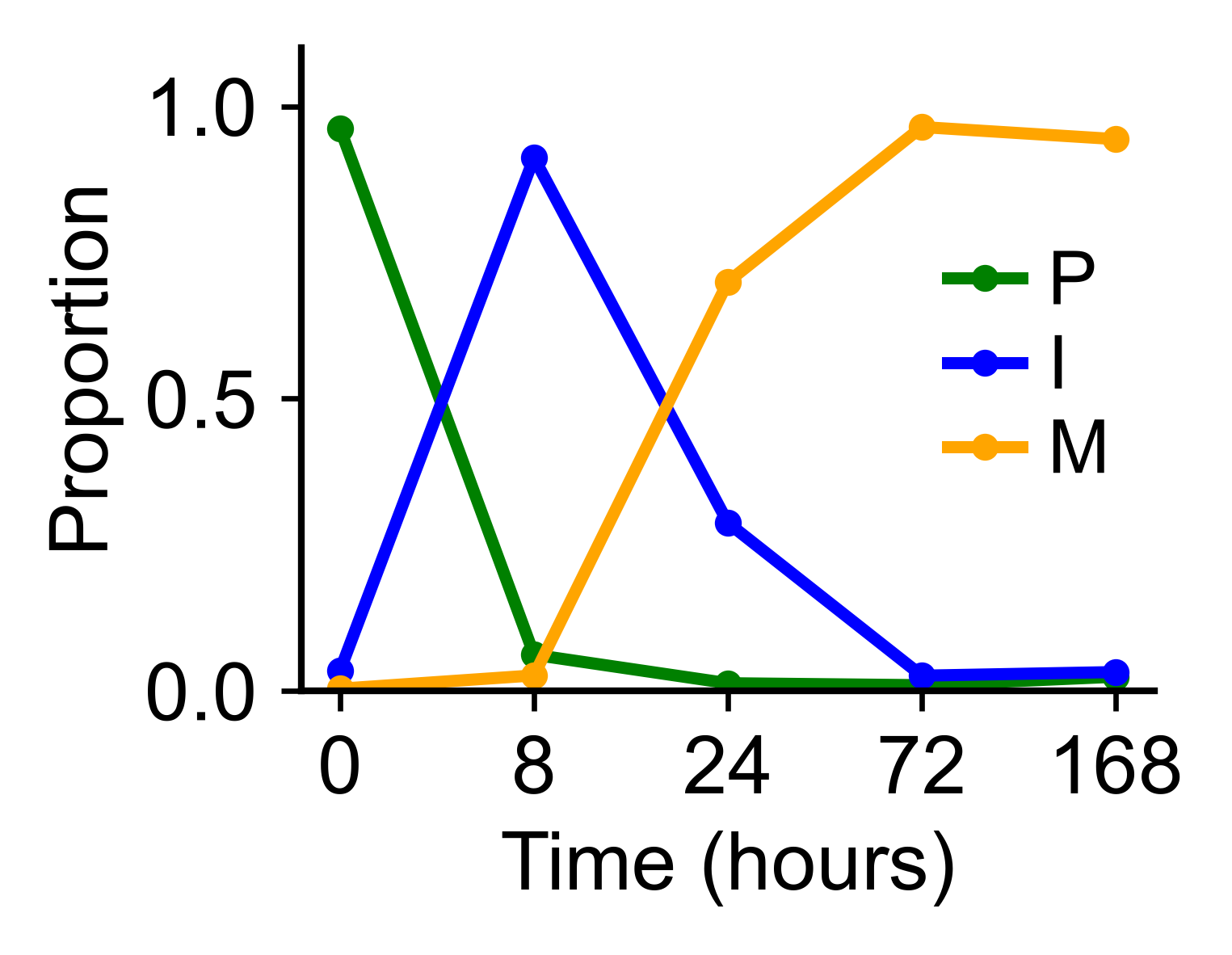}
            \put(3,80){\scriptsize\text{(a) A549 (Lung Cancer)}}
        \end{overpic}
    \end{subfigure}%
    \hspace{0.025\columnwidth}%
    \begin{subfigure}{0.28\columnwidth}
        \centering
        \begin{overpic}[width=\linewidth]{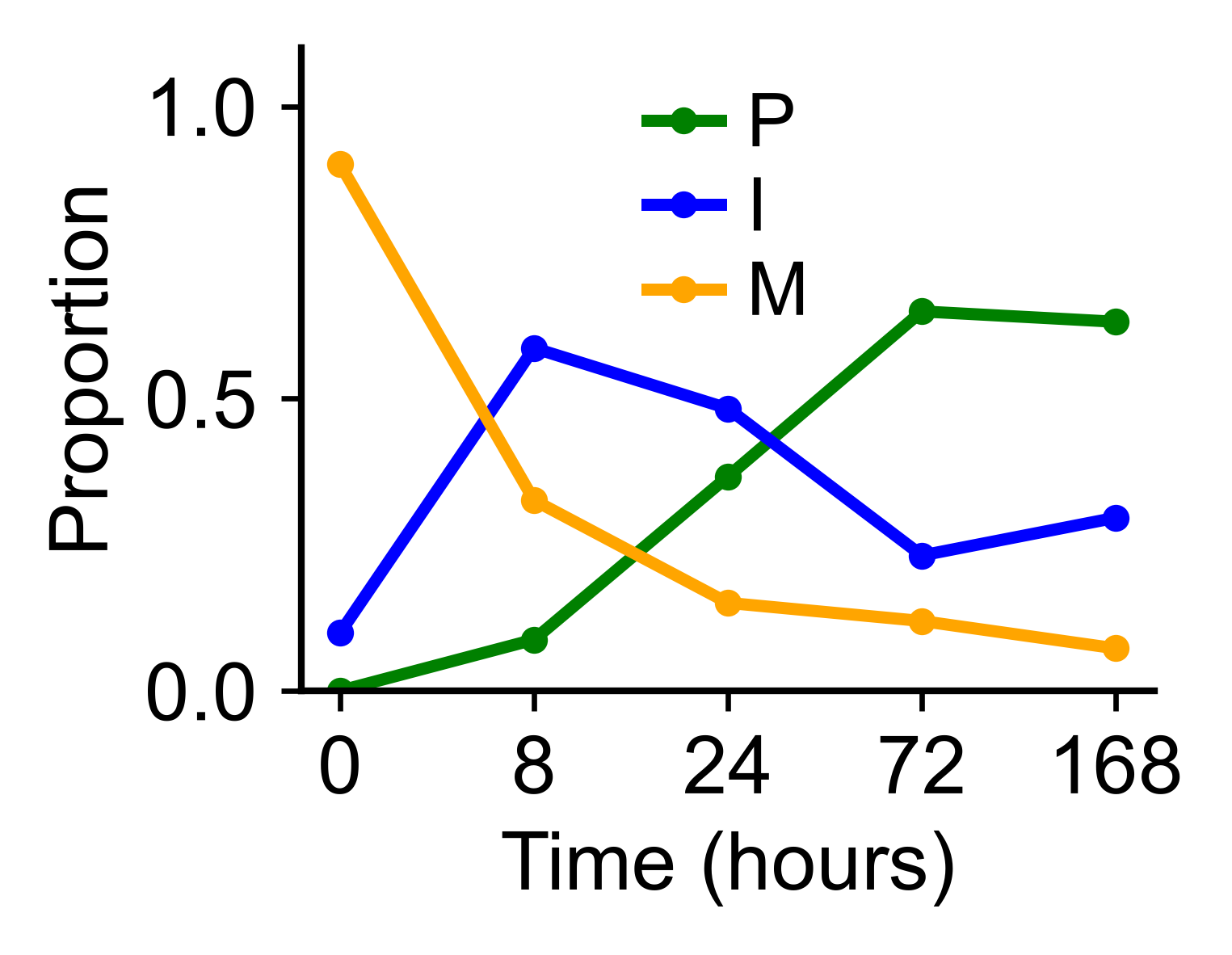}
            \put(3,80){\scriptsize\text{(b) DU145 (Prostate Cancer)}}
        \end{overpic}
    \end{subfigure}%
    \hspace{0.025\columnwidth}%
    \begin{subfigure}{0.28\columnwidth}
        \centering
        \begin{overpic}[width=\linewidth]{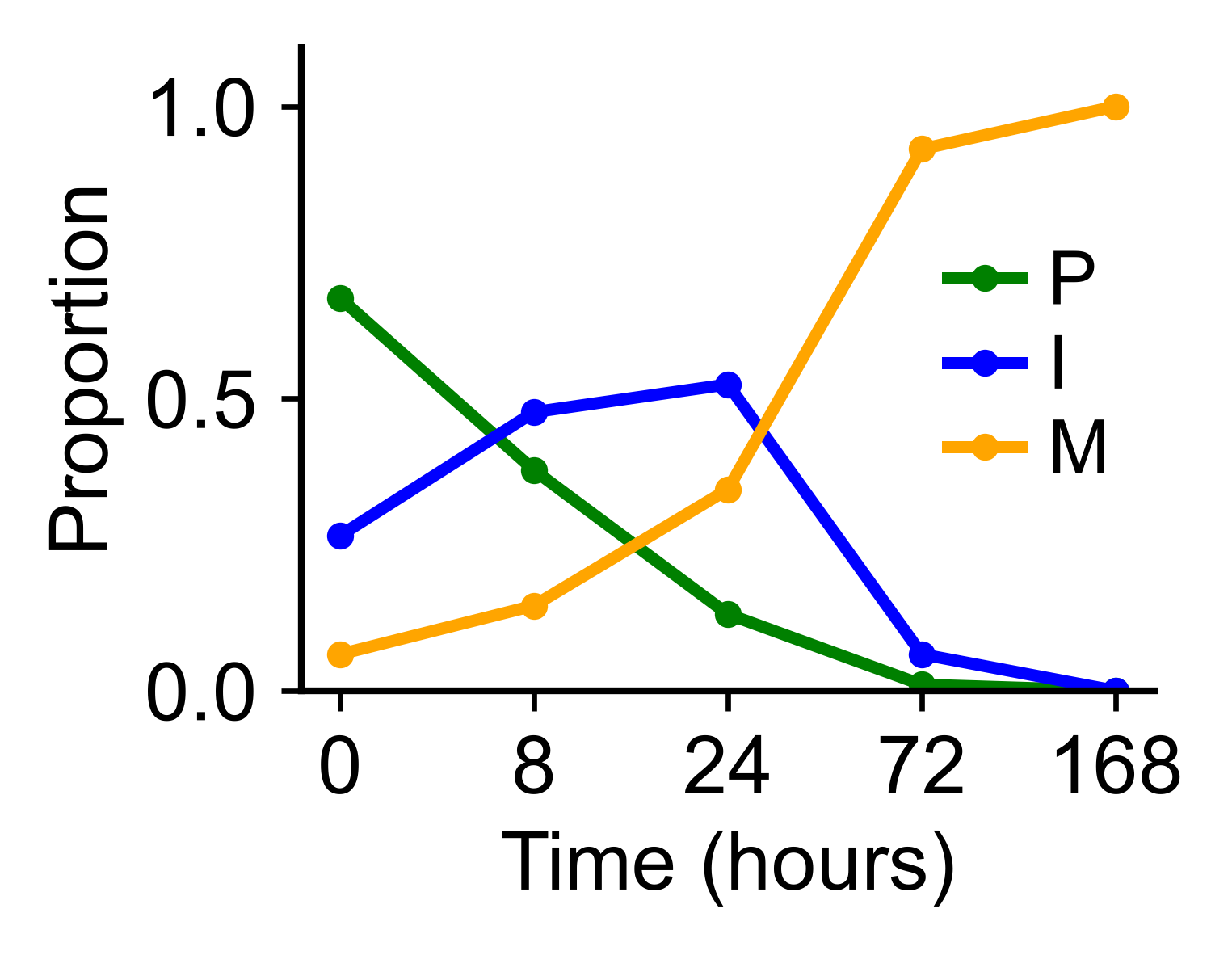}
            \put(3,80){\scriptsize\text{(c) OVCA420 (Ovarian Cancer)}}
        \end{overpic}
    \end{subfigure}

        \caption{Dynamics of three cancer cell populations over experimental time in (a) lung, (b) prostate, and (c) ovarian cancer cell lines. $P$, $I$, and $M$, respectively, denote proliferative, intermediate, and migratory cells. Time points are equally spaced for visualization, with labels indicating the actual experimental sampling times.}
        \label{fig:cell_line_traj}

\end{figure}

We used time-course scRNA-seq data of Cook and Vanderhyden (GSE147405) \cite{Cook-Data} to calibrate the spatially-homogeneous form of the model (\ref{sys1}). The data contains single-cell gene-expression of multiple human cancer cell lines subject to different stimuli with measurements at \(t=\{0,8,24,72,168\}\) hours. For the present analysis, we considered the TGF$\beta1$-induced time courses for A549 (lung cancer), DU145 (prostate cancer), and OVCA420 (Ovarian cancer). We clustered the single-cell expression profiles into three groups, and mapped them to the model states \(P\), \(I\), and \(M\) (see Methods). At each experimental time point, we calculated the proportion of cells in each state to construct the corresponding state trajectories (\autoref{fig:cell_line_traj}). Importantly, rather than restricting the models to the conventional proliferative-invasive dichotomy, the presence of the intermediate phenotype across the three cancer types provides experimental support to the three-state modeling framework adopted in model (\ref{sys1}).

The resulting trajectories show distinct patterns of state redistribution across the three cell lines. For A549 cells, the proliferative population \(P\) decreases rapidly after stimulation, accompanied by a transient increase in the intermediate population \(I\), which peaks at approximately 8 h and subsequently declines. This is followed by a progressive increase in the migratory population \(M\), which becomes the dominant population at later time points (\autoref{fig:cell_line_traj}a). DU145 cells display a contrasting pattern, with a gradual increase in \(P\) and a corresponding decline in \(M\), while \(I\) exhibits a transient response at early time points (\autoref{fig:cell_line_traj}b). In OVCA420 cells, \(P\) decreases over time, whereas \(M\) increases and becomes predominant at later time points; the intermediate population again exhibits a transient increase before declining (\autoref{fig:cell_line_traj}c). Thus, the three cell lines exhibit qualitatively distinct temporal redistribution among the three phenotypic states, providing diverse dynamical trajectories for subsequent model calibration.

These experimentally derived trajectories provide the data used for the subsequent estimation of the model parameters. \\

\subsection{Fitting Model to Data}
\begin{figure}[!htbp]
    \centering
    \begin{overpic}[width=0.30\textwidth]{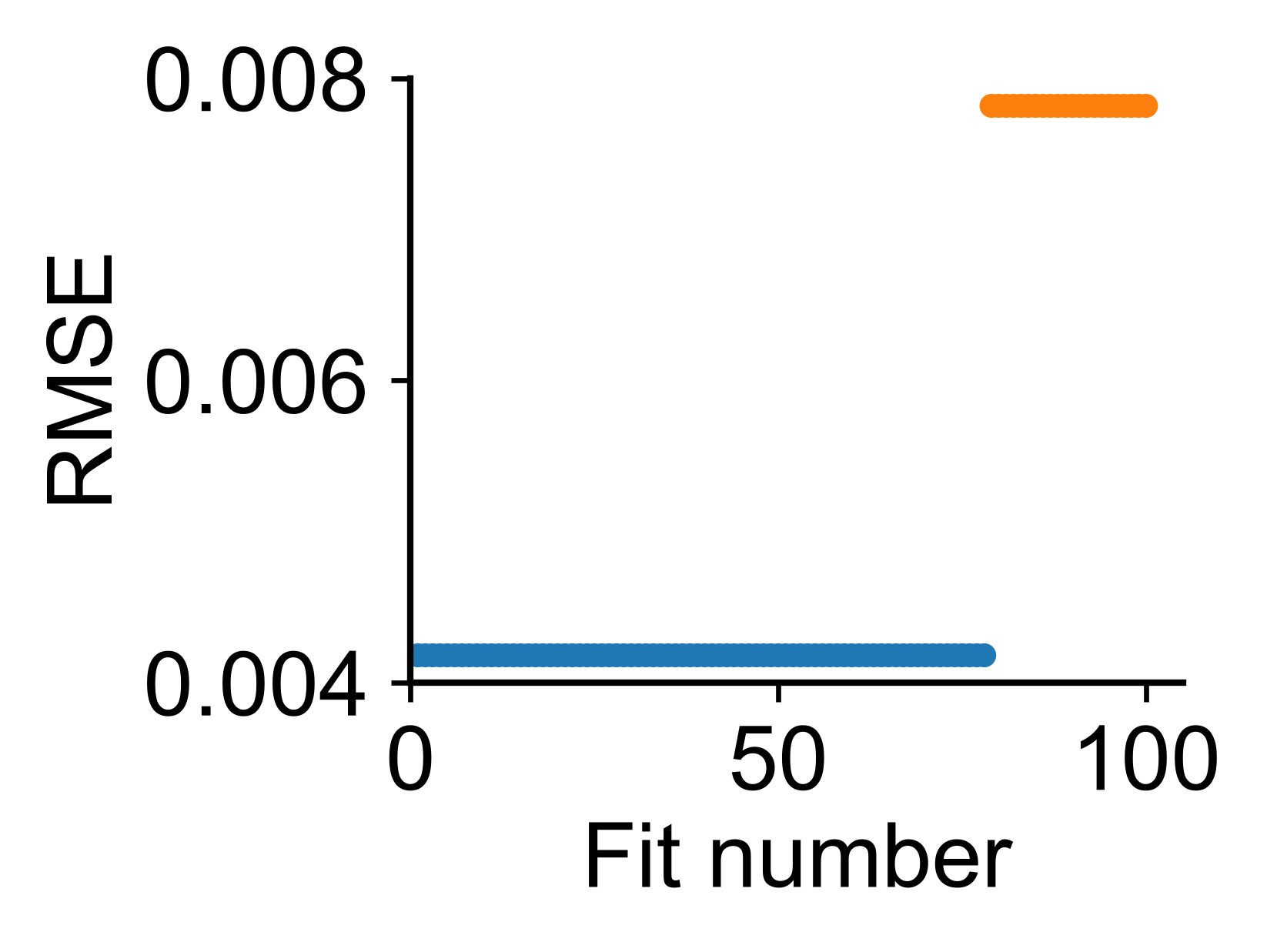}
        \put(30,80){\textbf{(A) A549}}
    \end{overpic}%
    \hspace{0.015\textwidth}%
    \begin{overpic}[width=0.30\textwidth]{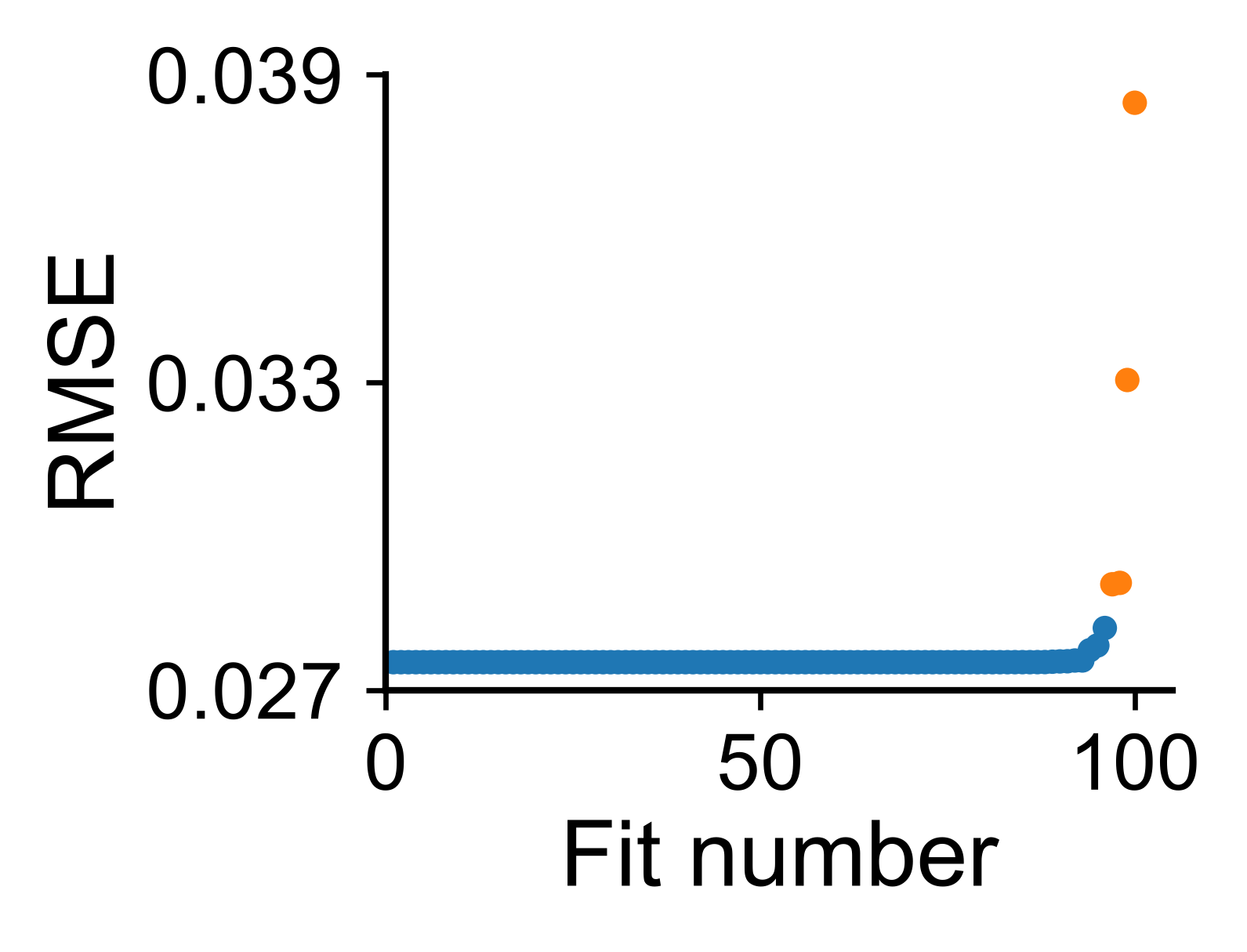}
        \put(30,80){\textbf{(B) DU145}}
    \end{overpic}%
    \hspace{0.015\textwidth}%
    \begin{overpic}[width=0.30\textwidth]{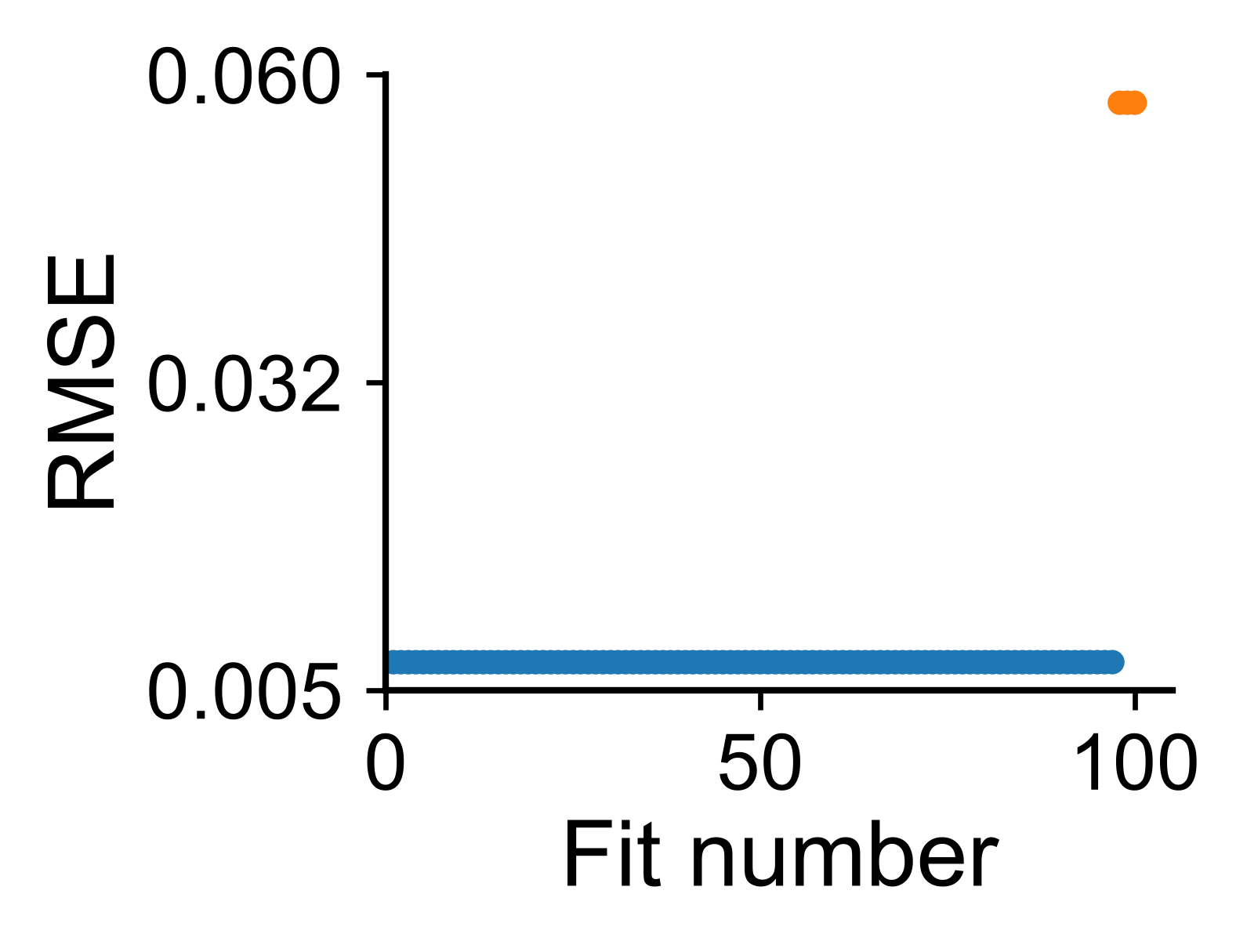}
        \put(30,80){\textbf{(C) OVCA420}}
    \end{overpic}

    \vspace{0.008\textheight}

    \begin{overpic}[width=0.30\textwidth]{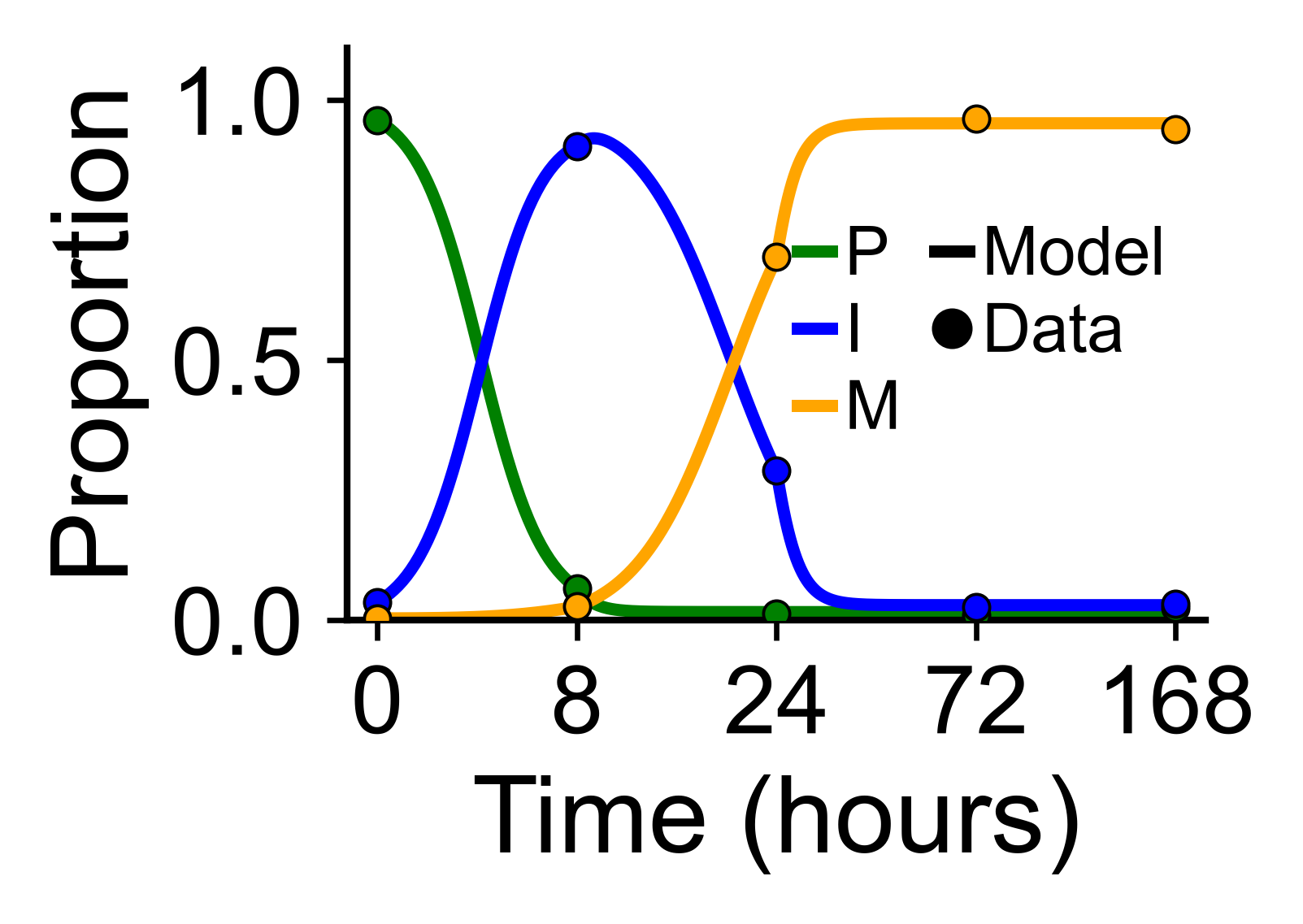}
    \end{overpic}%
    \hspace{0.015\textwidth}%
    \begin{overpic}[width=0.30\textwidth]{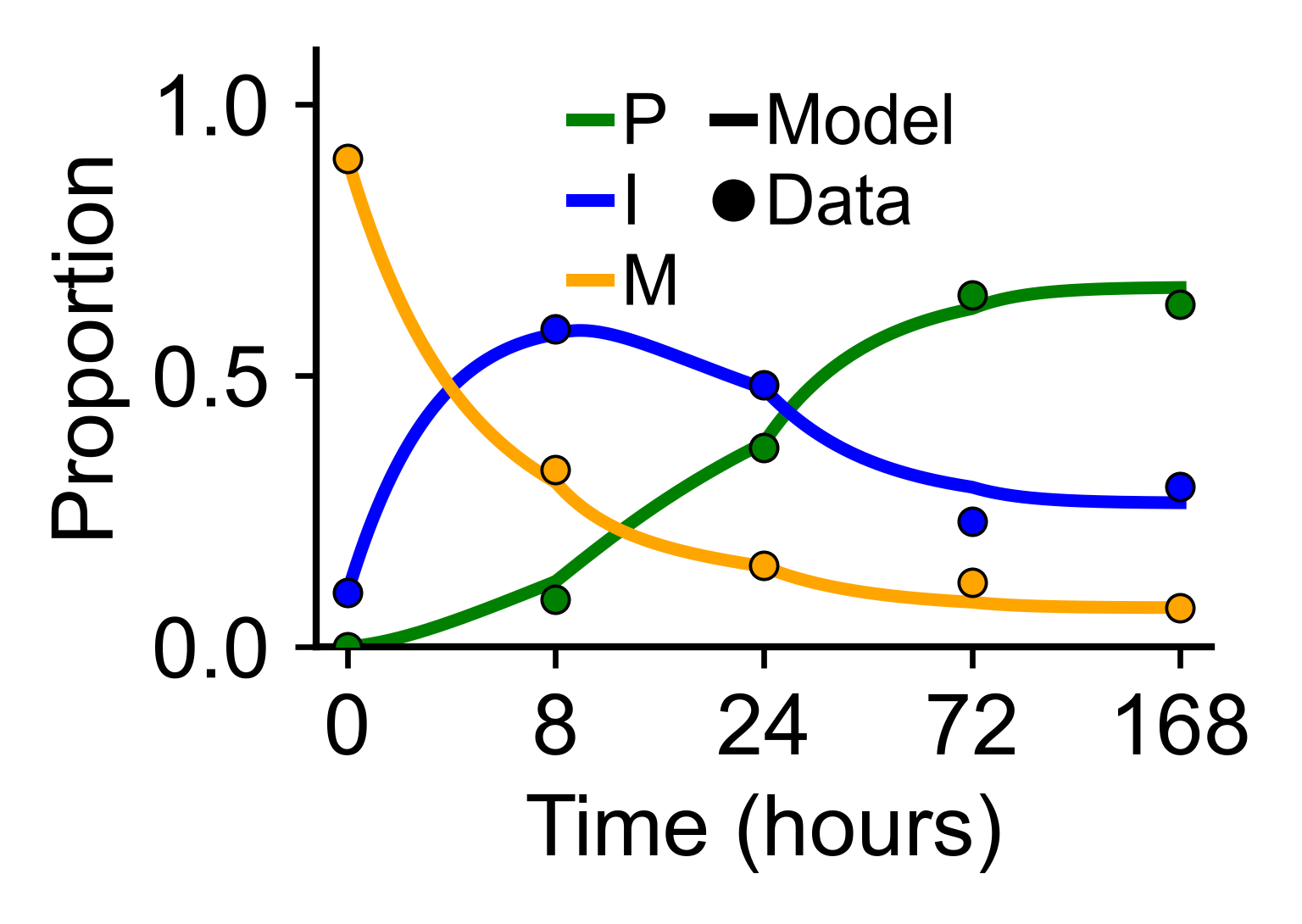}
    \end{overpic}%
    \hspace{0.015\textwidth}%
    \begin{overpic}[width=0.30\textwidth]{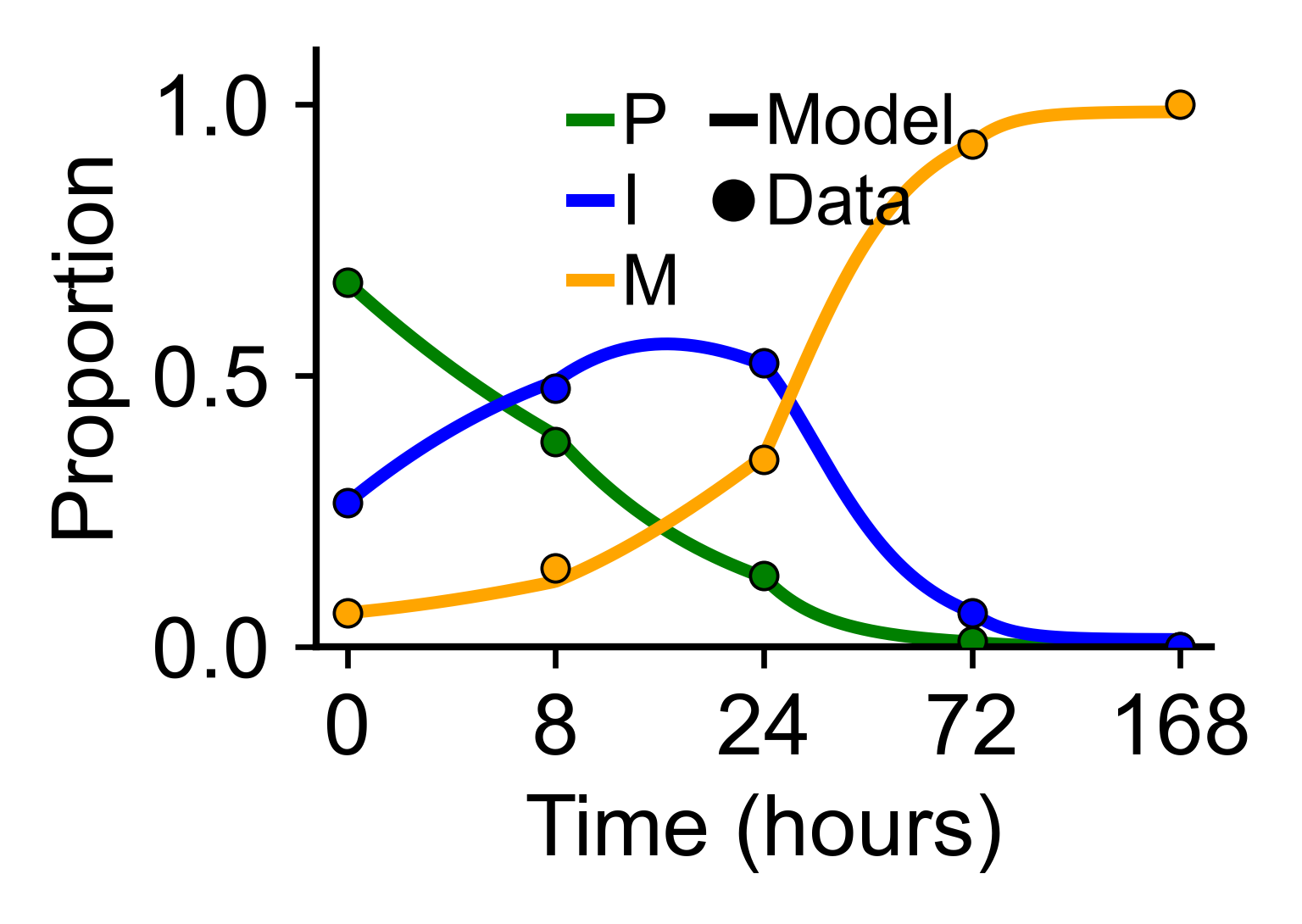}
    \end{overpic}

    \vspace{0.008\textheight}

    \begin{overpic}[width=0.30\textwidth]{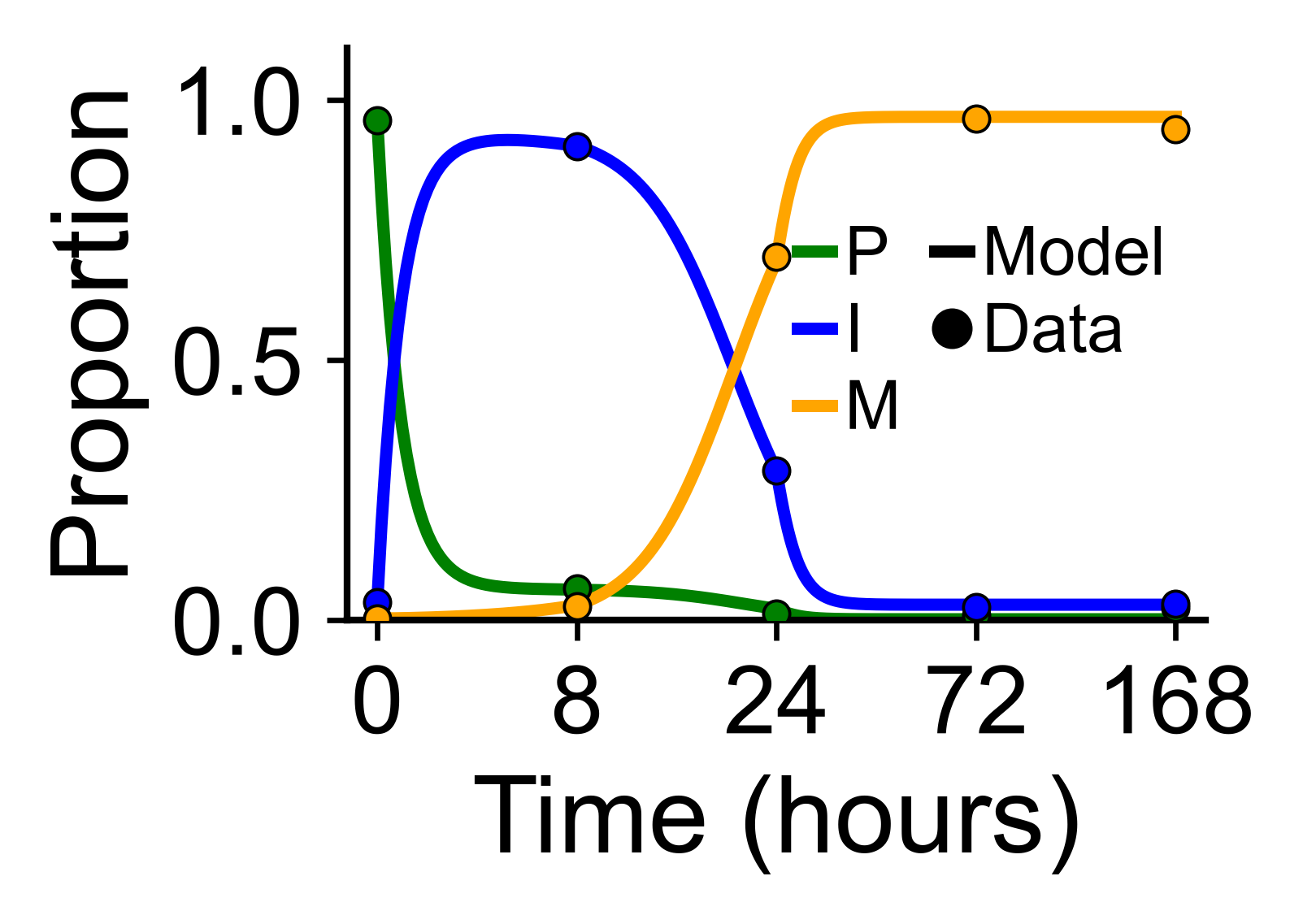}
    \end{overpic}%
    \hspace{0.015\textwidth}%
    \begin{overpic}[width=0.30\textwidth]{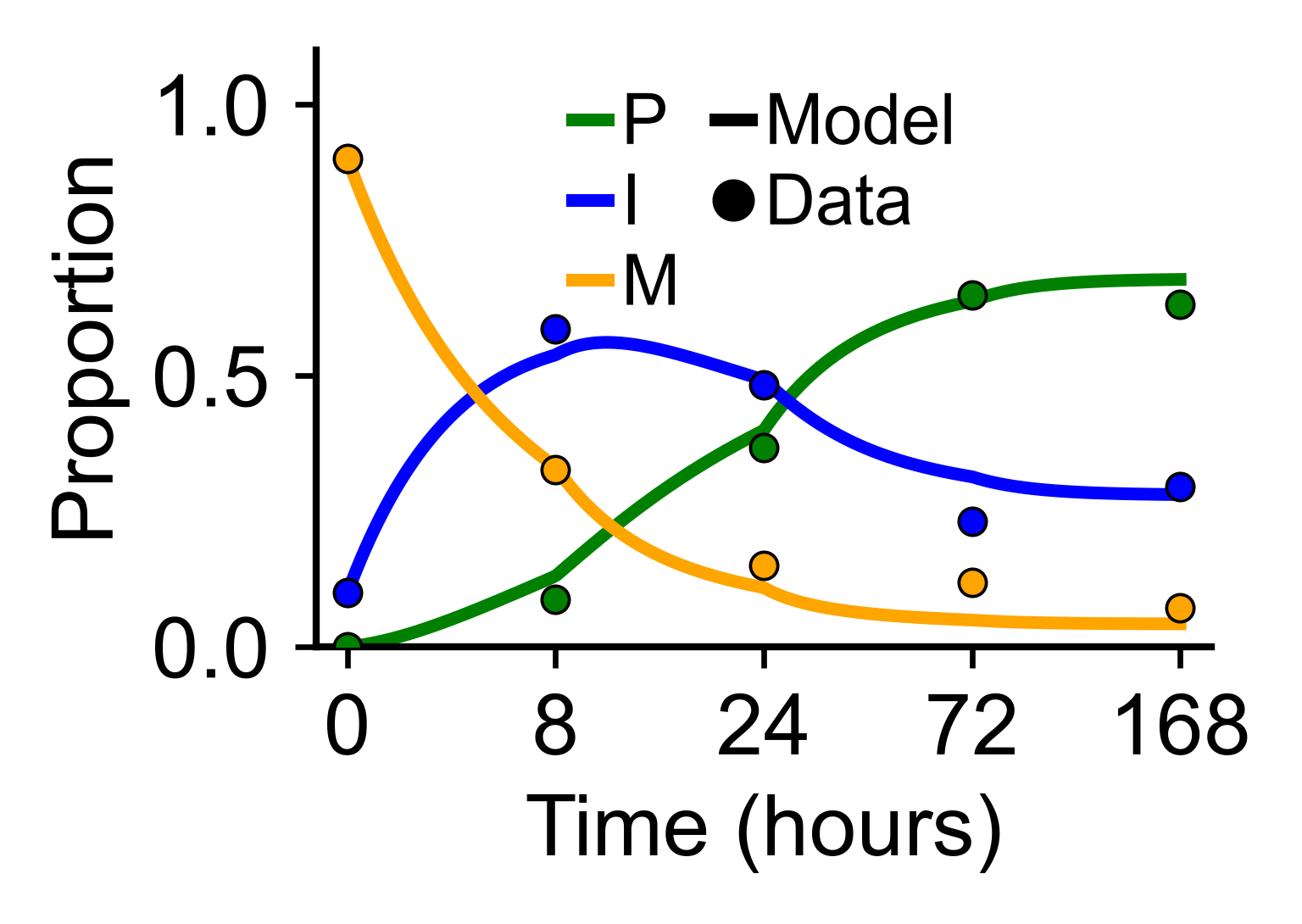}
    \end{overpic}%
    \hspace{0.015\textwidth}%
    \begin{overpic}[width=0.30\textwidth]{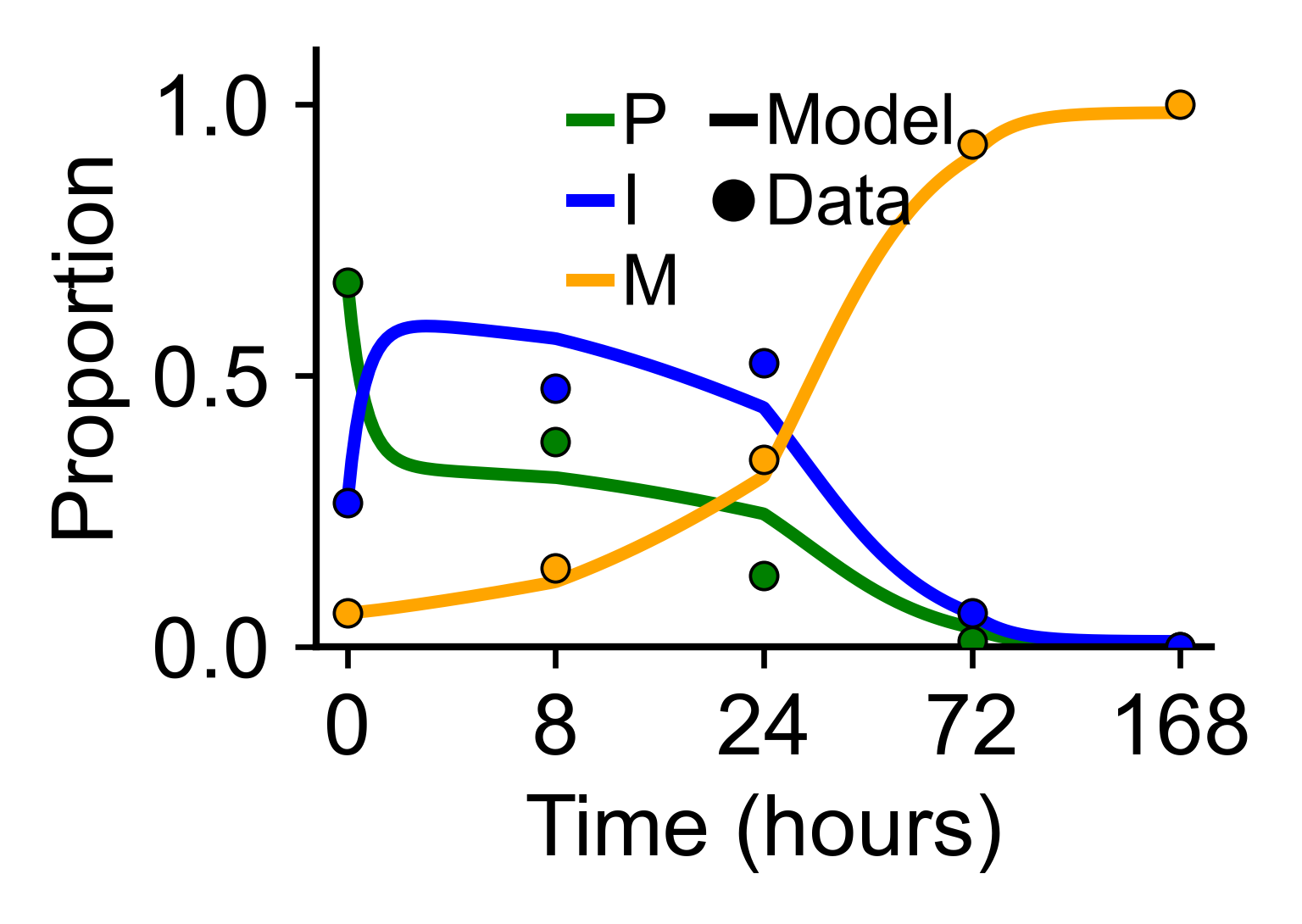}
    \end{overpic}

    \caption{Model calibration with experimentally derived state trajectories using 100 different initial parameter sets. Resulting RMSE values across the 100 fits for three data sets (top panel). Model and data fitting corresponding to the lowest RMSE fit (middle panel) and highest-RMSE fit (bottom panel). Parameter sets corresponding to lowest-RMSE fits in three cell lines are A549 (\(a = 0.37, \alpha= 0.001, K_1= 0.80, \beta = 0.01, \lambda = 0.82, K2 = 0.27, \gamma = 0.008\)), DU145 (\(a = 0.001, \alpha= 0.01, K_1= 0.001, \beta = 0.08, \lambda = 0.41, K2 = 0.001, \gamma = 0.18\)), and OVCA420 (\(a = 0.03, \alpha= 0.05, K_1= 0.02, \beta = 0.01, \lambda = 0.10, K2 = 0.06, \gamma = 0.001\)). \(K\) was fixed at \(1\).}
    \label{fig:RMSE}
\end{figure}

We fitted the spatially-homogeneous model trajectories to the experimentally derived state trajectories using bounded nonlinear least-squares. To examine the robustness of the fitted solution to the choice of initial parameter values, we performed 100 optimization runs - minimizing the RMSE between the model and experimental trajectories - each initialized with a parameter set sampled from the ranges \(0.0001\leq a,\alpha,K_1,\beta,K_2,\gamma\leq1\) and \(0\leq\lambda\leq1\) (see Methods). The resulting RMSE distributions and the corresponding lowest- and highest-RMSE fits for the three data sets are shown in Fig.~\ref{fig:RMSE}. 

Across the three cell lines, most initializations produced solutions with RMSE values clustered near the minimum, while a smaller number produced higher RMSE values (\autoref{fig:RMSE}, top row). The lowest-RMSE solutions closely reproduced the experimentally derived trajectories of all three states (\autoref{fig:RMSE}, middle row). The highest-RMSE solutions also captured the overall state dynamics, with differences from the experimental trajectories becoming more apparent at individual time points (\autoref{fig:RMSE}, bottom row). We therefore used the parameter set corresponding to the minimum RMSE of A549 cell line for subsequent numerical simulations. \\

\FloatBarrier

\subsection{Sensitivity analysis of the model}
\begin{figure}[!htbp]
    \centering

    \begin{subfigure}{0.30\columnwidth}
        \centering
        \begin{overpic}[width=\linewidth]{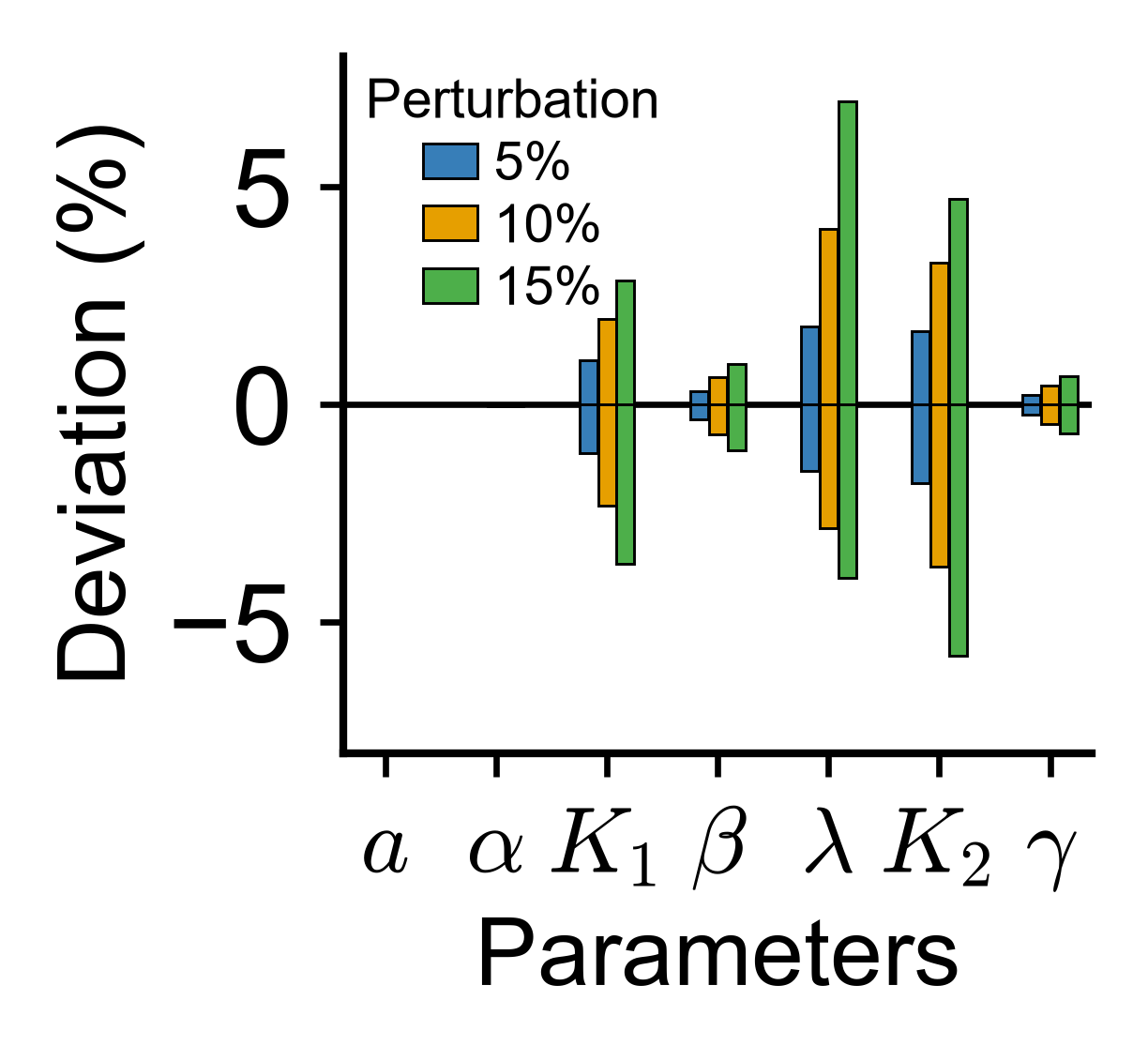}
            \put(3,92){\small\text{(a) A549}}
        \end{overpic}
    \end{subfigure}%
    \hspace{0.025\columnwidth}%
    \begin{subfigure}{0.30\columnwidth}
        \centering
        \begin{overpic}[width=\linewidth]{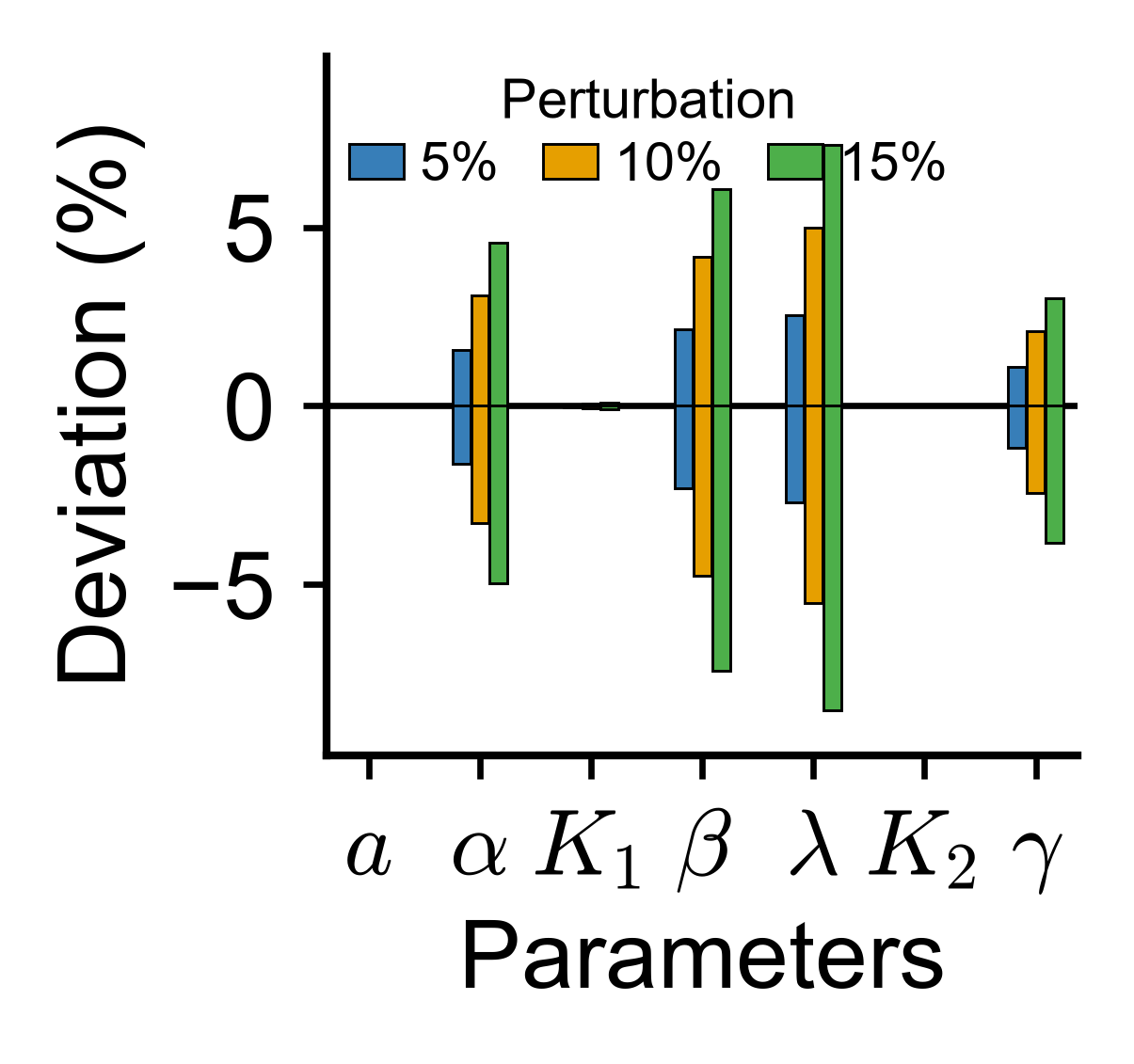}
            \put(3,92){\small\text{(b) DU145}}
        \end{overpic}
    \end{subfigure}%
    \hspace{0.025\columnwidth}%
    \begin{subfigure}{0.30\columnwidth}
        \centering
        \begin{overpic}[width=\linewidth]{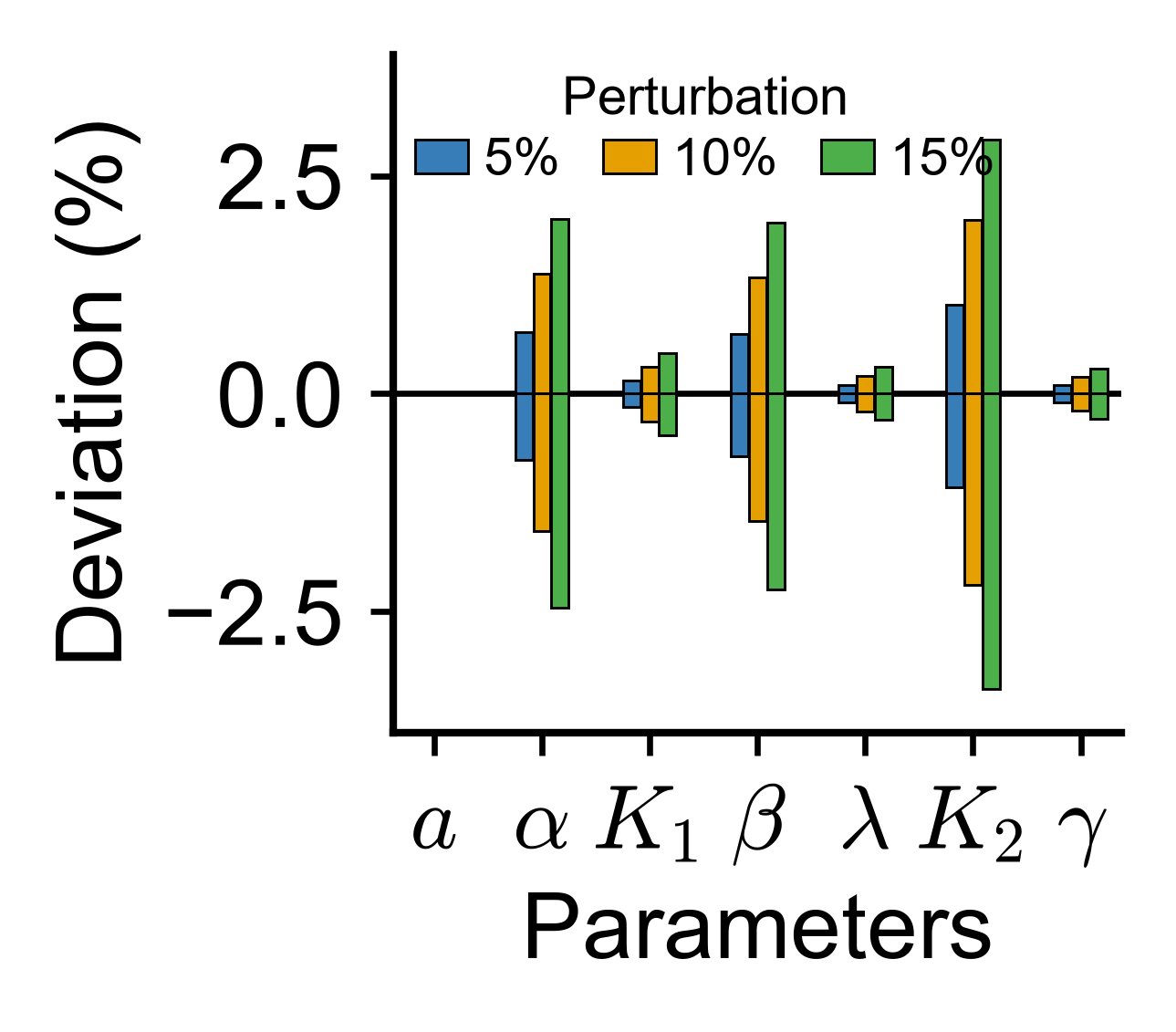}
            \put(3,92){\small\text{(c) OVCA420}}
        \end{overpic}
    \end{subfigure}
    
    \caption{Sensitivity analysis of the model to parameters. Minimum-RMSE parameter sets in each cancer type were individually perturbed and the resulting deviations in the model trajectories are shown.}
    \label{fig:sensitivity}
\end{figure}

Using the best-fit parameter set obtained for each cell line, we perturbed individual parameters by \(\pm5\%\), \(\pm10\%\), and \(\pm15\%\) and quantified the resulting relative RMS deviation of \(P\), \(I\), and \(M\) trajectories. This measure captures the overall departure of the perturbed trajectories from the calibrated solution (\autoref{fig:sensitivity}). The response we observe is both parameter- and cell-line-dependent, with \(\lambda\) generally producing the largest deviations in A549, DU145 and and \(K_2\) producing the largest deviations in A549, OVCA420 cell lines. The effects of the remaining parameters are comparatively smaller, although their influence varied across cell lines. Overall, the calibrated dynamics remained relatively stable under moderate perturbations, suggesting that the observed trajectories are not governed by a single parameter alone, but emerge from the collective interplay of multiple transition processes. This balance between sensitivity and robustness highlights how distinct parameter combinations can shape similar population-level dynamics while preserving the underlying structure of the model. \\

\FloatBarrier

\section{Traveling wave solutions of spatio-temporal model}
\begin{figure}[h!]
	\centering
	\includegraphics[width=0.95\textwidth]{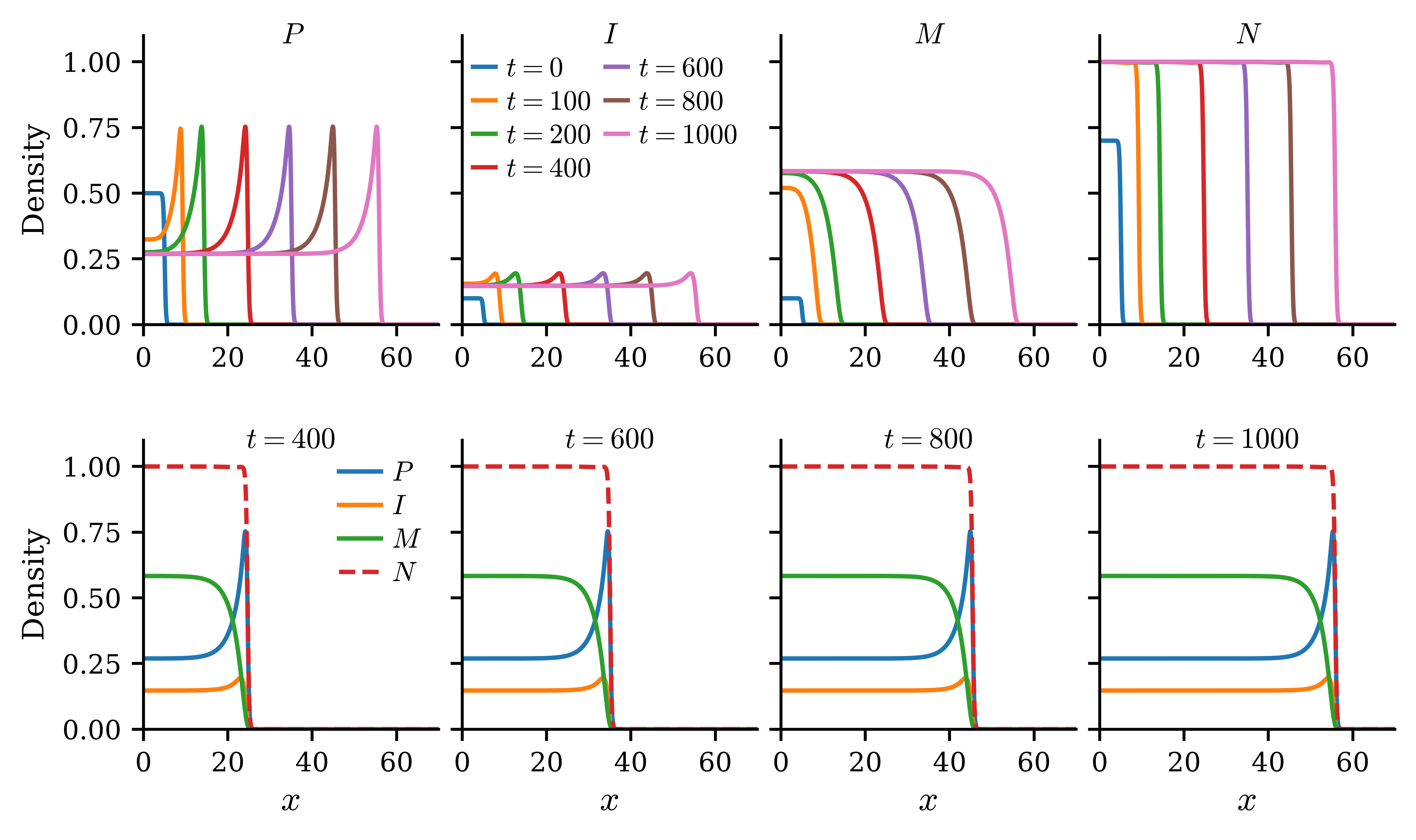}
	\caption{Numerical solutions of model (\ref{sys1}) subject to initial conditions \(P(x,0)=0.5, I(x,0) = M(x,0)=0.1\) for \(0 \le x \le 5 \) and 0 for \(x > 5\). Spatial profiles evolving from $t=0$ through $t=1000$ (upper panel). Snapshots of spatial density profiles at \(t=400\), \(600\), \(800\), and \(1000\), illustrating the shape-preserving propagation of the phenotype-specific profiles and the resulting traveling-wave regime (lower panel).} 
	\label{fig:TW_soln}
\end{figure}

We now revisit model (\ref{sys1}) in one spatial dimension to analyze traveling wave solutions of the form \(P(x,t)=p(\xi), I(x,t)=i(\xi), \text{and} \, M(x,t)=m(\xi)\), where $\xi=x-ct$ is the traveling coordinate and \(c \geq 0\) denotes the propagation speed of the wave.
\autoref{fig:TW_soln} shows traveling wave solutions of model (\ref{sys1}) which we obtained using method-of-lines approach within a finite-difference framework on the spatial domain \(x\in[0,70]\) over \(t\in[0,1000]\). The diffusion term was approximated using a second-order central-difference scheme. The resulting semi-discrete system of ordinary differential equations was integrated in time using a backward differentiation formula (see Methods).

Starting from a proliferative-dominated population, we observe a substantial redistribution of the three phenotypes as the invasion proceeds. Particularly, the migratory phenotype progressively becomes the most abundant population behind the advancing front, indicating an invasion-associated enrichment of motile cells (\autoref{fig:TW_soln}, upper panel). The snapshots at \(t=400,600,800,\) and \(1000\) further demonstrate that this phenotype-specific spatial organization is maintained as the invasion front advances (\autoref{fig:TW_soln}, lower panel). The \(M\) population forms a broad plateau behind the front, whereas \(P\) and \(I\) remain comparatively localized and exhibit localized peak with maximal densities near the advancing interface. The overall preservation of these spatial profiles under translation provides evidence for the emergence of a coherent traveling-wave regime. Thus, the model predicts a dynamically organized invasion front in which spatial motility and phenotypic plasticity are coupled: migratory cells sustain spatial propagation, while phenotypic transitions generate localized proliferative and intermediate populations at the leading interface.

\subsection{Minimum traveling wave speed}
We first write model (\ref{sys1}) in traveling wave coordinate \(\xi = (x-ct) \in (-\infty, +\infty)\) by using the following transformations
\[
\frac{\partial}{\partial t}
=
-c\frac{d}{d\xi}, \qquad
\nabla^2
=
 \frac{d^2}{d\xi^2}.
\]
Defining the total density as \( w(\xi) = p(\xi)+i(\xi)+m(\xi)\) we obtain 
\begin{equation}\label{sys2}
\begin{aligned}
-c\frac{dp}{d\xi}
&=
ap\left(1-\frac{\omega}{K}\right)-\left(\alpha+ K_1 i \right)p + \lambda \beta i,
\\[1ex]
-c\frac{di}{d\xi}
&=
\left(\alpha+ K_1 i \right)p - \left(\beta+ K_2 m \right) I + \gamma m,
\\[1ex]
-c\frac{dm}{d\xi}
&=
D \frac{d^2m}{d\xi^2} + \left[\left(1- \lambda \right)\beta + K_2 m \right]i - \gamma m.
\end{aligned}
\end{equation}

\noindent To obtain the minimum wave speed we identify the dispersion relation, which relates the travelling wave speed with the dynamics at the leading front. We observe that at
the leading front, cell densities are small, and hence we can linearize system (\ref{sys2}) about the leading edge \((p,i,m)=(0,0,0)\) and obtain

\begin{equation}\label{sys3}
\begin{aligned}
c\frac{dp}{d\xi} + \left(a-\alpha\right)p + \lambda \beta i &= 0,
\\[1ex]
c\frac{di}{d\xi} + \alpha p - \beta i + \gamma m &= 0,
\\[1ex]
c\frac{dm}{d\xi} + D \frac{d^2m}{d\xi^2} + \left(1- \lambda \right)\beta i - \gamma m &= 0.
\end{aligned}
\end{equation}

Substituting the ansatz 
$
(p,i,m)
=
(A,B,C)e^{-\theta\xi},
\theta>0$, and $A,B, C \geq 0 $ constants, we obtain

\begin{equation}\label{sys4}
\begin{aligned}
\left(-c \theta +a -\alpha\right)A + \lambda \beta B + 0.C &= 0,
\\[1ex]
\alpha A - (c\theta +\beta)B + \gamma C &= 0,
\\[1ex]
0.A + (1-\lambda) \beta B + \left(D \theta^2 + -c\theta - \gamma m\right) &= 0.
\end{aligned}
\end{equation}

The corresponding system can be put in matrix form as

\begin{equation}\label{matrix-eqn}
\underbrace{
\begin{bmatrix}
c\theta-a+\alpha && -\lambda\beta && 0\\
-\alpha && c\theta+\beta && -\gamma\\
0 && -(1-\lambda)\beta && c\theta+\gamma-D \theta^2
\end{bmatrix}
}_{M}
\begin{bmatrix}
A\\
B\\
C
\end{bmatrix}
=\mathbf 0.
\end{equation}

The dispersion relation is obtained from $Det(M) = 0$, as we ensure $A,B,C \neq 0$, which gives traveling wave speed $c$ as function of $\theta$. However, equation~\eqref{matrix-eqn} does not yield a closed-form expression for $c(\theta)$. We therefore discuss the following special cases.

\subsubsection{Case (a): $\lambda=1$, i.e., no spontaneous transition from \(I\) to \(M\) happens}
For $\lambda=1$, $Det(M) = 0$ gives
\begin{equation}
(c\theta+\gamma-D \theta^2)
\left[(c\theta-a+\alpha)(c\theta+\beta)-\alpha\beta\right]
=0.
\end{equation}

The first factor gives the dispersion relation

\begin{equation}
\label{eq:disp1}
c(\theta)
=
D \theta-\frac{\gamma}{\theta},
\end{equation}

Since $c'(\theta)
=
D +\frac{\gamma}{\theta^2}>0$, $c(\theta)$ 
doesn't have a local minima, and therefore the dispersion relation does not give a condition for the minimum wave speed. In this situation, our aim is to find $\theta_{min}$ and substitute in system (\ref{eq:disp1}) to obtain $c_{min} = c(\theta_{min})$. 

The second factor simplifies to
\begin{equation}
(c\theta)^2+(\beta-a+\alpha)c\theta-a\beta=0,
\end{equation}

which gives
\[
c(\theta)
=
\frac{
a-\alpha-\beta
+
\sqrt{(\beta-a+\alpha)^2+4a\beta}
}{2\theta}.
\]

Equating this expression with \eqref{eq:disp1} gives

\[
2D \theta^2-2\gamma
=
a-\alpha-\beta
+
\sqrt{(\beta-a+\alpha)^2+4a\beta}.
\]

Since the square-root term is non-negative,
\[
2D \theta^2
\ge
2\gamma+a-\alpha-\beta.
\]

Therefore,
\[
\theta
\ge
\theta_{\min}
=
\sqrt{
\frac{2\gamma+a-\alpha-\beta}
{2D }
}.
\]

Since $c(\theta)$ is strictly increasing, the minimum admissible wave speed is attained at $\theta=\theta_{\min}$, 
\begin{equation}
\label{eq:min_ws_1}
c_{\min}
=
\frac{a-\alpha-\beta}{2}
\sqrt{
\frac{2D }
{2\gamma+a-\alpha-\beta}
},
\quad
\text{provided that } a>\alpha+\beta.
\end{equation}

\subsubsection{Case (b): $\lambda=0$, i.e., no spontaneous transition from \(I\) to \(P\) happens}

For $\lambda=0$, $Det(M) = 0$ gives
\begin{equation}
(c\theta-a+\alpha)
\left[
(c\theta+\beta)(c\theta+\gamma-D \theta^2)
-\beta\gamma
\right]
=0.
\end{equation}

The first factor immediately gives
\begin{equation}
\label{eq:disp2}
c(\theta)
=
\frac{a-\alpha}{\theta},
\end{equation}

with
$
c'({\theta})
=
-\frac{a-\alpha}{\theta^2}<0 $ for $a>\alpha$, implying that $c(\theta)$ is strictly decreasing. The second factor gives
\[
-(c\theta)^2
+
(-\beta-\gamma+D \theta^2)c\theta
+\beta D \theta^2
=0,
\]

whose non-negative solution is
\[
c\theta
=
\frac{
-\beta-\gamma+D \theta^2
+
\sqrt{
(-\beta-\gamma+D \theta^2)^2
+4\beta D \theta^2
}
}{2}.
\]

Equating this with $c\theta=a-\alpha$ in (\ref{eq:disp2}) gives
\[
2(a-\alpha)
=
-\beta-\gamma+D \theta^2
+
\sqrt{
(-\beta-\gamma+D \theta^2)^2
+4\beta D \theta^2
}.
\]

Since the square-root term is non-negative,
\[
D \theta^2
\le
2(a-\alpha)+\beta+\gamma.
\]

Hence,
\[
\theta
\le
\theta_{\max}
=
\sqrt{
\frac{
2(a-\alpha)+\beta+\gamma
}
{D }
}.
\]

Since $c(\theta)$ is strictly decreasing, the minimum admissible wave speed is attained at $\theta=\theta_{\max}$, giving
\begin{equation}
\label{eq:min_ws_2}
c_{\min}
=
(a-\alpha)
\sqrt{
\frac{D }
{2(a-\alpha)+\beta+\gamma}
},
\quad \text{provided that } a > \alpha.
\end{equation}

\subsubsection{Case (c): $\lambda= \gamma = 0$, i.e., no spontaneous transition from \(I\) to \(P\) or \(M\) to \(I\) happens}
In this case, $Det(M) = 0$ gives
\begin{equation}
(c\theta-a+\alpha)
\left[(c\theta+\beta)(c\theta-D \theta^2\right]
=0.
\end{equation}

The third factor gives the dispersion relation which is an increasing function of $\theta$
\begin{equation}{\label{eq:disp3}}
c(\theta) = D \theta
\end{equation}

From the first two factors, note that
\[c(\ge0) = \frac{(a-\alpha-\beta) + \sqrt{(a-\alpha-\beta)^2+4(a-\alpha)\beta}}{2\theta}, \qquad \text{provided that } a\ge \alpha+\beta\].

Equating this with (\ref{eq:disp3}), yields
\[2D \theta^2 = (a-\alpha-\beta) + \sqrt{(a-\alpha-\beta)^2+4(a-\alpha)\beta}\].

Since the square-root term is non-negative,
\[\theta\ge \theta_{min} = \sqrt{\frac{a-\alpha-\beta}{2D}}\] 

Substituting $\theta_{min}$ in (\ref{eq:disp3}) gives the minimum wave speed 
\begin{equation}
\label{eq:min_ws_3}
c_{min} = \sqrt{\frac{D (a-\alpha-\beta)}{2}}, \quad \text{provided that } a>\alpha+\beta
\end{equation}

\noindent To compare the analytical minimum wave speeds obtained in ~\eqref{eq:min_ws_1}, ~\eqref{eq:min_ws_2}, and ~\eqref{eq:min_ws_3} with the numerically observed wave speed, we performed numerical simulations over a substantially large spatial domain \(x\in[0,150]\) and time interval \(t\in[0,1000]\). To quantify the propagation speed, we tracked the position of the invasion front over time by identifying, at each simulation time, the spatial location \(x_f(t)\) at which the total population \(N\) crossed the threshold \(N=K/2\). 
To minimize the contribution of transient dynamics and to ensure that the traveling wave solutions were established, only front positions for \(t\geq500\) were considered. The numerical wave speed was estimated from the slope of a linear least-squares fit of \(x_f(t)\) against time. 

\begin{figure}[!htbp]
	\centering
	\includegraphics[width=0.9\textwidth]{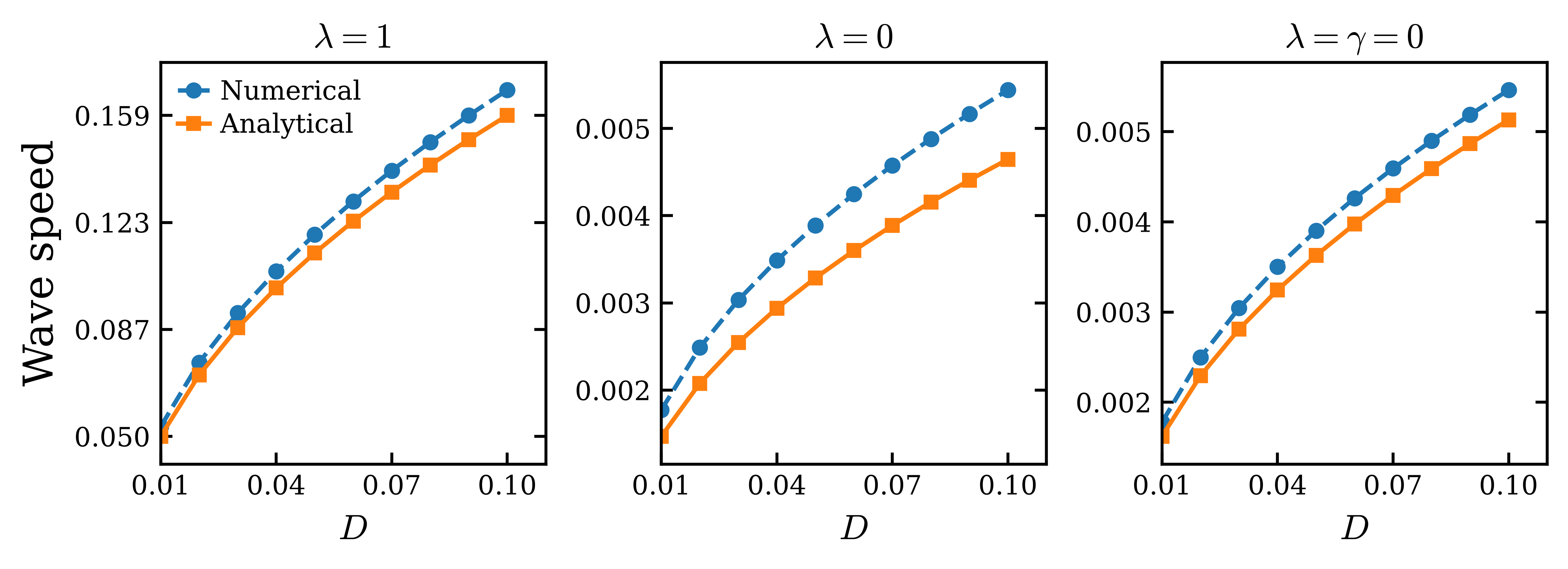}
	\caption{Comparison of analytical and numerical wave speeds as a function of the diffusion coefficient \(D\) for three phenotypic-transition regimes: \(\lambda =1\) implies \(I\) can only spontaneously switch back to \(P\) and not to \(M\), \(\lambda =0\) implies \(I\) can only spontaneously switch to \(M\) and not to \(P\), \(\lambda = \gamma=0\) implies neither \(I\) to \(P\) nor  \(M\) to \(I\) switching is possible. The procedure of numerical simulations is mentioned in methods. Parameters are same as in \autoref{fig:TW_soln}}
	\label{fig:WaveSpeed}
\end{figure}

The results presented in \autoref{fig:WaveSpeed} show a remarkable agreement between analytical and numerical wave speeds while revealing a crucial role of phenotypic plasticity, in addition to cellular motility, in determining the speed of tumor invasion. When \(I\) cells reversibly switch to \(P\) phenotype (\(\lambda=1\)), the invasion front propagates substantially faster than when the reversible transition from \(I\) to \(P\) stops (\(\lambda =0\)), with the difference reaching more than 30-fold at the highest diffusion coefficient considered. This striking contrast suggests that the fate of cells along the \(P\)-\(I\)-\(M\) phenotypic axis can profoundly influence the collective advance of the tumor front, even though spatial diffusion acts only through the migratory phenotype. Eliminating spontaneous transitions from \(I\) to \(P\) and \(M\) to \(I\) (\(\lambda=\gamma=0\)) results in a similarly low propagation speed, further emphasizing that the invasion dynamics emerge from the interplay between phenotypic interconversion and spatial spreading, rather than from diffusion alone. Nevertheless, across all three transition regimes, increasing \(D\) consistently leads to a monotonic increase in the speed of the overall tumor invasion front.

\FloatBarrier

\section{Approximate Traveling Wave }

In addition to determining the wave speed, it is important to study the qualitative structure of the traveling wave profiles. For this purpose, we adopt a perturbation approach similar to that introduced by Canosa for reaction--diffusion systems arising in tumor growth and cell migration. This method provides approximate analytical traveling wave solutions when diffusion effects are relatively small compared with the reaction dynamics. \

Rescaling the traveling wave coordinate by $ z=-\xi/c$, the traveling wave system (\ref{sys2}) assumes the form

\begin{equation}\label{approx TW system}
\begin{aligned}
\frac{dp}{dz}
&=
ap\left(1-\frac{\omega}{K}\right)-\left(\alpha+ K_1 i \right)p + \lambda \beta i,
\\[1ex]
\frac{di}{dz}
&=
\left(\alpha+ K_1 i \right)p - \left(\beta+ K_2 m \right) I + \gamma m,
\\[1ex]
\frac{dm}{dz}
&=
\frac{Da}{c^2} \frac{d^2m}{dz^2} + \left[\left(1- \lambda \right)\beta + K_2 m \right]i - \gamma m.
\end{aligned}
\end{equation}

We introduce a perturbation parameter $\epsilon = 1/c^2$, which is assumed to satisfy $0 < \epsilon \ll 1$ corresponding to a sufficiently large wave speed, $c \ge c_{min}$. Under this conditions, the diffusion term in system (\ref{approx TW system}) becomes a small perturbation. Assuming asymptotic solutions in the form of regular perturbation expansion,  
\[p(z;\epsilon) = \sum_{r=0}^{\infty} p_r(z) \epsilon^r, \quad i(z;\epsilon) = \sum_{r=0}^{\infty} i_r(z) \epsilon^r, \quad m(z;\epsilon) = \sum_{r=0}^{\infty} m_r(z) \epsilon^r,\]

at leading order $\mathcal{O}(1)$, the approximate traveling wave is governed by
\begin{equation}\label{approx}
\begin{aligned}
\frac{dp}{dz}
&=
ap\left(1-\frac{\omega}{K}\right)
-(\alpha+K_1i)p
+\lambda\beta i,
\\[1ex]
\frac{di}{dz}
&=
(\alpha+K_1i)p
-(\beta+K_2m)i
+\gamma m,
\\[1ex]
\frac{dm}{dz}
&=
\left[(1-\lambda)\beta+K_2m\right]i
-\gamma m,
\end{aligned}
\end{equation}

where the subscripts on $p_0, i_0, m_0, \omega_0$ have been omitted for simplicity of notation. \\

We seek a solution of system (\ref{approx}) satisfying 
\[(p,i,m)\to(0,0,0) := E_0 \quad \text{ as } z\to-\infty, \text{ implying that } x \to +\infty,\]
and
\[(p,i,m)\to(p^*,i^*,m^*) :=E_* \quad \text{ as } z\to+\infty, \text{ implying that } x \to -\infty,\] 
where $E_0$ and $E_*$ are equilibrium points of system (\ref{approx}). These asymptotic conditions correspond to the normal tissue region ahead of the wave and the tumor region behind the invasion front, respectively. 

In the subsequent sections, we aim to: (a) establish instability of equilibrium point $E_0$, (b) construct the positively invariant region $\Omega$, (c) rule out periodic orbits in $\Omega$, and
(d) identify a unique, stable interior equilibrium point \(E^*\) in $\Omega$. These steps will establish a heteroclinic orbit corresponding to the approximate traveling wave.

\subsection{Stability of $E_0$}
The Jacobian matrix of system (\ref{approx}) is,
\[
J(p,i,m)=
\begin{pmatrix}
a\left(1-\dfrac{\omega}{K}-\dfrac{p}{K}\right)-(\alpha+K_1i)
&&
-\dfrac{ap}{K}-K_1p+\lambda\beta
&&
-\dfrac{ap}{K}
\\[2ex]
\alpha+K_1i
&&
K_1p-\beta-K_2m
&&
\gamma-K_2i
\\[2ex]
0
&&
(1-\lambda)\beta+K_2m
&&
K_2i-\gamma
\end{pmatrix}
\]

At the equilibrium point $E_0$ of system (\ref{approx})
\[
J(E_0)=
\begin{pmatrix}
a-\alpha & \lambda\beta & 0\\
\alpha & -\beta & \gamma\\
0 & (1-\lambda)\beta & -\gamma
\end{pmatrix}.
\]

The characteristic polynomial of $J(E_0)$ is
\[\ \eta^3 + B_1 \eta^2 + B_2 \eta +B_3 = 0\]

where $B_1 = (\alpha+\beta+\gamma-a),\ B_2 = (\alpha-a)(\beta+\gamma) + \lambda \beta (\gamma - \alpha),\ B_3 = -a \lambda \beta \gamma$. \\

\noindent As $P(0) < 0$, and $P(\eta) \rightarrow + \infty$ as $\eta \rightarrow + \infty$, $J(E_0)$ has at least one eigenvalue with positive real part, corresponding to the positive real root of the characteristic polynomial. Hence, $E_0$ is always locally unstable. 


A further characterization of eigenvalues can be established by exploiting the structure of \(J(E_0)\). For \(0<\lambda<1\), define the positive diagonal matrix
\[
D=\operatorname{diag}\left(
1,\sqrt{\frac{\alpha}{\lambda\beta}},
\sqrt{\frac{\alpha(1-\lambda)}{\lambda\gamma}}
\right).
\]
The matrix \(S=D^{-1}J(E_0)D\) is symmetric and is given by
\[
S=
\begin{pmatrix}
a-\alpha & \sqrt{\alpha\lambda\beta} & 0\\
\sqrt{\alpha\lambda\beta} & -\beta
& \sqrt{\gamma(1-\lambda)\beta}\\
0 & \sqrt{\gamma(1-\lambda)\beta} & -\gamma
\end{pmatrix}.
\]
Since \(S\) is similar to \(J(E_0)\), the two matrices have the same eigenvalues, which are therefore all real. Consider the lower-right principal submatrix
\[
S_1=
\begin{pmatrix}
-\beta & \sqrt{\gamma(1-\lambda)\beta}\\
\sqrt{\gamma(1-\lambda)\beta} & -\gamma
\end{pmatrix}.
\]
The trace and determinant of \(S_1\) satisfy
\[
\operatorname{tr}(S_1)=-(\beta+\gamma)<0,
\qquad
\det(S_1)=\lambda\beta\gamma>0.
\]
Hence, both eigenvalues of \(S_1\) are negative. By the eigenvalue interlacing theorem for symmetric matrices ~\cite[Theorem~4.3.17]{interlacing-theorem}, at least two eigenvalues of \(S\), and thus of \(J(E_0)\), are negative. Furthermore,
\[
\det J(E_0)=a\lambda\beta\gamma>0
\]
proves that the remaining eigenvalue is positive, which we also established above by exploiting the limiting cases of the characteristic polynomial. Therefore, for \(0<\lambda<1\), \(E_0\) is a hyperbolic saddle with exactly one-dimensional unstable manifold, which will provide an unstable direction through which trajectories can emanate from \(E_0\).

At \(\lambda=1\), one can easily verify that \(E_0\) is again a hyperbolic saddle with a one-dimensional unstable manifold. 

Similarly, at \(\lambda=0\), the eigenvalues are
\[
\eta_1=a-\alpha,\qquad
\eta_2=0,\qquad
\eta_3=-(\beta+\gamma).
\]
Hence, when \(a>\alpha\), \(E_0\) is a non-hyperbolic equilibrium with a one-dimensional unstable manifold, along which trajectories can depart from \(E_0\).

We now define a positively invariant region and claim that the unstable manifold of $E_0$ is trapped within the region $\Sigma$.

\begin{lemma}
Let $\Sigma=\left\{(p,i,m)\in\mathbb{R}_{>0}^{3}\right\}$ be the open region bounded by three coordinate planes and \(p+i+m = K\). Then \(\Sigma\) is positively invariant under the flow generated by system (\ref{approx}).
\end{lemma}

\begin{figure}[htbp!]
	\centering
	\includegraphics[width=0.6\textwidth]{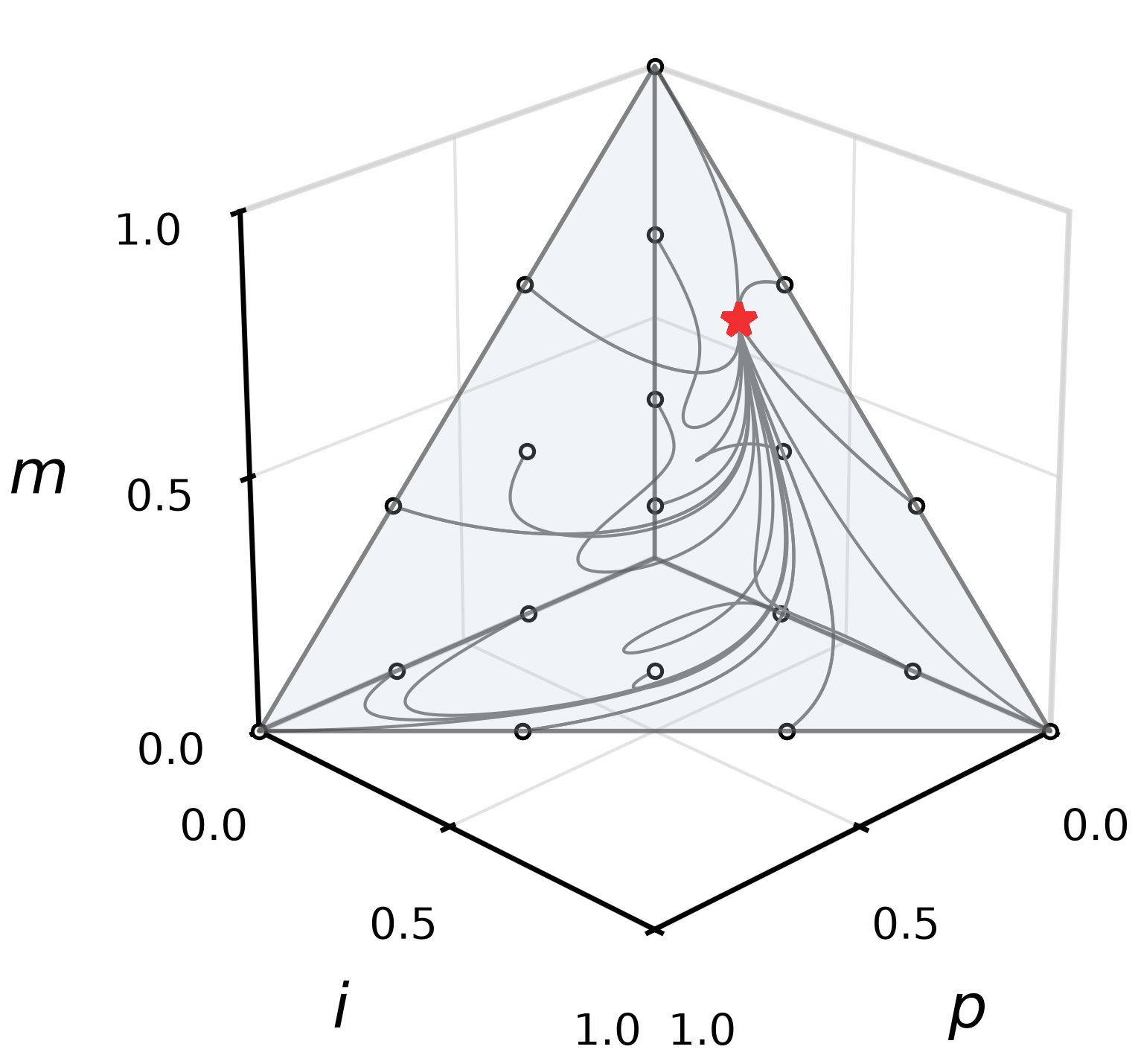}
	\caption{Positively Invariant Region. The sampled trajectories in the vector field starting from boundaries of the positive invariant region converge to a single point. Small circles represent initial points of the trajectories and red star represents the end point of the trajectories.}
	\label{fig:positive_invariance}
\end{figure}

\begin{proof}

To establish the positive invariance of $\Sigma$, we show that the
vector field associated with system ~\eqref{approx} does
not point outward across its boundary. 
On the boundary $p=0$, 
\[
\left.\frac{dp}{dz}\right|_{p=0}
=\lambda\beta i\geq 0.
\]
Similarly, on $i=0$ and $m=0$, we have
\[
\left.\frac{di}{dz}\right|_{i=0}
=\alpha p+\gamma m\geq 0 
\quad \text{and} \quad
\left.\frac{dm}{dz}\right|_{m=0}
=(1-\lambda)\beta i\geq0,
\quad \text{respectively}.
\]
Also note that, 
\[
\left.\frac{d\omega}{dz}\right|_{w=K}=0.
\]

Thus, the vector field points inward or is tangent to each
boundary plane and therefore a trajectory initiated in \(\Sigma\) can't leave $\delta\Sigma$. Hence, $\Sigma$ is positively invariant under the flow generated by system \eqref{approx} as illustrated in \autoref{fig:positive_invariance}.
\end{proof}

\FloatBarrier

\subsection{No Periodic Orbits}
\begin{theorem}
Let \(B\) be \(C^1(\Sigma)\), where \(\Sigma \subset \mathbb{R}^3\) is a simply connected region . 
Then system \eqref{approx} has no nontrivial periodic orbit lying in \(\Sigma\) if \(K_2 \le K_1\) .
\end{theorem}

\begin{proof}


Suppose, for contradiction, that a nontrivial periodic orbit with period \(T\) exists in \(\Sigma\). We first show that \(p\not\equiv0\) along this orbit. Otherwise, the first equation of system \(\eqref{approx}\) gives \(\lambda\beta i\equiv0\), implying \(i\equiv0\) since \(\lambda,\beta>0\). The third equation then reduces to \(m'=-\gamma m\), which admits no nontrivial periodic solution for \(\gamma>0\). Hence \(p\not\equiv0\), and the nonnegativity of \(p\) yields
\[
\int_0^T p(s)\,ds>0.
\]

Adding the equations of system \(\eqref{approx}\), and setting \(q=w-K\), we obtain 
\[
q'=-\frac{a}{K}pq,
\]

Integrating, we get
\[
q(T)=q(0)\exp\left(
-\frac{a}{K}\int_0^T p(s)\,ds
\right).
\]
By periodicity, \(q(T)=q(0)\). Since \(a,K>0\) and \(\int_0^T p(s)\,ds>0\), the exponential factor is strictly less than one, so \(q(0)=0\). Consequently, \(q\equiv0\), and therefore \(w\equiv K\) along the periodic orbit.

On the plane $w=K$, we have $m=K-p-i$, and system
\eqref{approx} reduces to
\[
\begin{aligned}
p'&=-(\alpha+K_1i)p+\lambda\beta i,\\
i'&=(\alpha+K_1i)p
-\big[\beta+K_2(K-p-i)\big]i +\gamma(K-p-i).
\end{aligned}
\]

The corresponding phase region is the triangle
\[
\mathcal T=\{(p,i)\in\mathbb R_{>0}^{2}, p+i< K\}.
\]

Taking \(B(p,i)=1/i\), we note that the divergence is
\[
\begin{aligned}
D(p,i) &:= \frac{\partial (Bp')}{\partial p}
+\frac{\partial (Bi')}{\partial i} \\
&= (K_2-K_1) -\frac{\alpha}{i} - \frac{\alpha p+\gamma(K-p)}{i^2} \\
&< 0 \quad \text{if} \quad K_2<K1 
\end{aligned}
\]


Therefore, by the Bendixson–Dulac criterion, the reduced planar system has no periodic orbit in \(\mathcal T\),
contradicting the assumed periodic orbit in \(\Sigma\). Hence, system \eqref{approx} admits no nontrivial periodic orbit in \(\overline{\Sigma}\).


\end{proof}

\subsection{Existence, uniqueness, and stability of the interior equilibrium}
It is straightforward to show that

\[ E^* := (p^*, i^*, m^*) = \left(
\frac{\lambda\beta i^*}
{\alpha+K_1i^*}, i^*, 
\frac{(1-\lambda)\beta i^*}
{\gamma-K_2i^*} \right) \]
is a positive interior equilibrium point of system (\ref{approx}), provided \(i^* \in (0, \gamma/K_2)\) is a positive solution of 
\[
\frac{\lambda\beta i^*}
{\alpha+K_1i^*}
+i^*
+
\frac{(1-\lambda)\beta i^*}
{\gamma-K_2i^*}
=K.
\]



To establish the existence and uniqueness of a positive solution, define
\[
F(i)
=
\frac{\lambda\beta i}
{\alpha+K_1i}
+
i
+
\frac{(1-\lambda)\beta i}
{\gamma-K_2i}
-
K
\]
Note that 
\(
F(0)<0
\)
and
\(
F(i)=+\infty \) as \(i \to \gamma/K_2\). By intermediate value theorem there exists at least one solution of \(F(i)=0\).
Also, for $0<\lambda<1$, $F(i)$ is strictly increasing on
$\left(0,\gamma/K_2\right)$ as
\[
F'(i)
=
\frac{\lambda\alpha\beta}
{(\alpha+K_1i)^2}
+1+
\frac{(1-\lambda)\beta\gamma}
{(\gamma-K_2i)^2}
>0.
\]
The strict monotonicity of $F$ ensures that 
\[
i^*\in\left(0,\frac{\gamma}{K_2}\right).
\]
is a unique solution of \(F(i)=K\). Consequently, \(E^*\) is a unique interior equilibrium point of system (\ref{approx}). 

We will now show that \(E^*=(p^*,i^*,m^*)\) is locally asymptotically stable. Using the equilibrium relations and defining
\[
r=\frac{ap^*}{K},\quad
x=\alpha+K_1i^*,\quad
g=(1-\lambda)\beta+K_2m^*,\quad
y=\gamma-K_2i^*,\quad
h=\frac{\alpha p^*}{i^*},
\]
the Jacobian \(J(p,i,m)\) evaluated at \(E^*\) takes the form
\[
J(E^*)=
\begin{pmatrix}
-(r+x)&h-r&-r\\
x&-(g+h)&y\\
0&g&-y
\end{pmatrix}.
\]
The characteristic polynomial is
\begin{equation} \label{char_pol}
\det(\mu I-J(E^*))
=\mu^3+B_1\mu^2+B_2\mu+B_3.
\end{equation}
where
\[
B_1=r+x+g+h+y,
B_2=gr+gx+hr+hy+rx+ry+xy,
B_3=r(gx+hy+xy).
\]
Since \(r,x,g,h,y>0\), it follows immediately that
\[
B_1>0,\qquad B_2>0,\qquad B_3>0.
\]
The remaining Routh--Hurwitz condition is verified by noting that
\[
\begin{aligned}
B_1B_2-B_3
={}&(g+h+x+y)\\
&\times\left(
gr+gx+hr+hy+r^2+rx+ry+xy
\right)>0.
\end{aligned}
\]
Thus, every eigenvalue of \(J(E^*)\) has a negative real part, and therefore the unique positive equilibrium is locally asymptotically stable. 

Next, we will establish that \(E^*\) is a stable node. The
discriminant of (\ref{char_pol}) is
\[
\Delta = B_1^2B_2^2-4B_2^3-4B_1^3B_3
-27B_3^2+18B_1B_2B_3.
\]

Substituting the expressions for $B_1,B_2,B_3$ and
simplifying gives the factorization
\[
\Delta=Q^2R,
\]
where
\[
Q=r^2-r(g+h+x+y)+gx+hy+xy
\]
and
\[
R=(x-y-g+h)^2+4gh.
\]
Since $g,h>0$, we have $R>0$, and hence \(\Delta\geq 0\).

A nonnegative discriminant implies that all the roots of (\ref{char_pol}) are real, which proves that all the eigenvalues of $J(E^*)$ are real and negative. Therefore, $E^*$ is a stable node.

\subsection{Numerical Illustration of a Heteroclinic Orbit}
\begin{figure}[htbp!]
	\centering
	\includegraphics[width=0.85\textwidth]{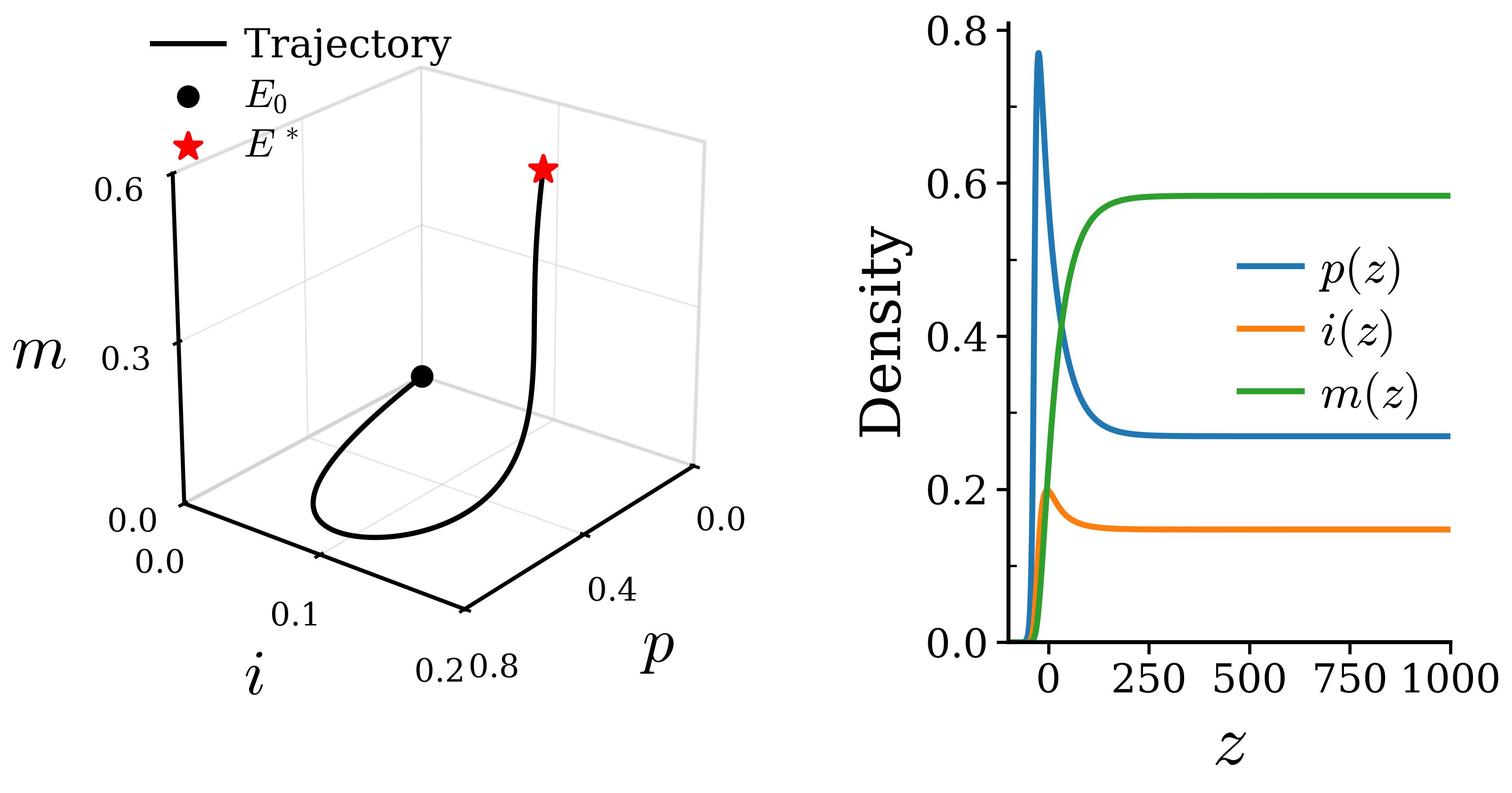}
	\caption{Illustration of the heteroclinic orbit connecting \(E_0\) and \(E^*\) for system (\ref{approx}). (Left) Trajectory (unstable manifold of the saddle) in the \((p,i,m)\)-phase space departing from the origin indicated by a black circle and approaching the interior equilibrium indicated by a red star, respectively. The trajectory is generated by integrating from a small perturbation of \(E_0\) along its unstable eigenvector. (Right) corresponding traveling wave profile of the solution trajectory in traveling wave coordinate \(z\).}
	\label{fig:hetero}
\end{figure}

Having established that \(E_0\) is a saddle equilibrium and \(E^*\) is locally asymptotically stable, we investigate numerically whether the unstable manifold of \(E_0\) connects these two equilibria. To establish this, we integrate system (\ref{approx}) from a small perturbation of \(E_0\) along its unstable eigenvector and examine the resulting trajectory in phase space. \autoref{fig:hetero}(a) shows the computed trajectory in the \((p,i,m)\)-phase space, departing from the tumor-free equilibrium \(E_0\) and approaching the interior equilibrium \(E^*\) along its stable manifold. The corresponding population profiles are presented in \autoref{fig:hetero}(b). As \(z\) increases, the proliferative and intermediate populations initially exhibit transient increases before approaching their respective positive equilibrium densities, whereas the migratory population increases monotonically towards its equilibrium value. Thus, all three populations converge to the phenotypically heterogeneous tumor-associated state \(E^*\).

The computed trajectory provides numerical evidence of a heteroclinic connection between \(E_0\) and \(E^*\), consistent with the asymptotic conditions imposed on the approximate traveling-wave solution. In the spatial context, this connection describes the transition from tumor-free tissue ahead of the invasion front \((i.e., \ z\to-\infty \ \text{or} \ x \to +\infty)\), to an established tumor region behind the invasion front \((i.e., \ z\to+\infty \ \text{or} \ x \to -\infty)\), where proliferative, intermediate, and migratory populations coexist. Consequently, the approximate traveling-wave solution captures not only the advance of the invasion front but also the establishment of the underlying phenotypic composition of the tumor.

\FloatBarrier

\section{Discussion}

In this study, we investigated tumor invasion through a three-phenotype extension of the go-or-grow framework, incorporating both spontaneous and cell–cell interaction-mediated phenotypic transitions. Unlike conventional two-phenotype models, the present framework explicitly accounts for an intermediate population connecting proliferative and migratory states. The time-course scRNA-seq data from three cancer cell lines provide experimental support for considering these distinct populations and reveal that their temporal redistribution can vary considerably across cancer types. In particular, the contrasting trajectories observed in DU145 compared with A549 and OVCA420 highlight the importance of accounting for cancer-specific phenotypic dynamics rather than assuming a uniform transition pattern. By calibrating the spatially-homogeneous model against these trajectories, we establish a data-informed basis for investigating how phenotypic composition and interconversion influence spatial invasion.

A key finding of the traveling-wave analysis is that invasion speed is strongly influenced by the directionality of phenotypic transitions, in addition to the diffusivity of migratory cells. Although increasing diffusivity consistently enhances wave propagation, the predicted minimum speed is substantially higher when intermediate cells can spontaneously transition back to the proliferative phenotype (\(\lambda=1\)) than when this transition is absent (\(\lambda=0\) or \(\lambda=\gamma=0\)). The difference exceeds 30-fold at the highest diffusivity considered. This result is particularly noteworthy because the migratory phenotype is the only population endowed with spatial diffusion in the model. It therefore indicates that the ability of cells to move is not, by itself, sufficient to determine the rate of collective invasion; the transitions linking proliferative, intermediate, and migratory states also shape the propagation of the tumor front. The phenotype-specific wave profiles further suggest a spatial organization in which migratory cells occupy a broad region behind the front, while proliferative and intermediate populations remain concentrated near the advancing interface. Taken together, these findings extend the two-phenotype traveling-wave perspective of classical go-or-grow models by showing how intermediate states and alternative switching pathways can modify invasion dynamics.

The approximate traveling-wave analysis provides a complementary description of this invasion process in phase space. The heteroclinic trajectory connecting the tumor-free and tumor-associated equilibria represents the transition from an uninvaded tissue region ahead of the front to a region occupied by all three tumor-cell populations behind it. Thus, the traveling wave can be interpreted not merely as the spatial spread of a motile population, but as the establishment of a tumor-associated phenotypic composition through coordinated population transitions. Some limitations of the present framework should nevertheless be acknowledged. The experimental calibration is based on temporal cell-state proportions from a limited number of in-vitro cancer cell lines and does not directly quantify spatial interactions or establish their causal contribution to phenotypic switching. Moreover, the assumption that only migratory cells diffuse is a simplifying representation of phenotype-dependent motility. Incorporating spatially resolved experimental data, microenvironmental regulation, and motility across multiple phenotypes would provide a natural direction for extending the model and assessing its relevance to tumor invasion in vivo.

\section{Methods}
\subsection{scRNA-seq preprocessing and cell-state classification}
The expression data were provided as gene-by-cell UMI count matrices. The matrices used in the analysis contained 13,239 gene features and 3,568 cells for A549, 14,018 gene features and 2,853 cells for DU145, and 13,208 gene features and 665 cells for OVCA420. Following quality control, normalization, scaling, and selection of highly variable genes, the cells were projected onto lower dimension space using principal components analysis (PCA). The first 15 principal components were used to construct a 15-nearest-neighbour graph, , which was subsequently partitioned using the Leiden clustering to identify groups of cells with similar transcriptional profiles. The resulting cluster identifiers were mapped to \(P\), \(I\), and \(M\) using the dataset-specific cluster assignments established for each dataset. Following state assignment, cells were grouped according to their experimental sampling time. For each time point, the number of cells assigned to \(P\), \(I\), and \(M\) was divided by the total number of classified cells at that time point to obtain the corresponding state fractions. These fractions were used as the experimental observations for model calibration.

\subsection{Parameter estimation and model calibration}
Model parameters were estimated by minimizing the discrepancy between the model-predicted and experimentally derived state proportions at the measured time points. For a given parameter set, the model was numerically integrated from the experimentally observed initial state composition, and the resulting \(P\), \(I\), and \(M\) trajectories were normalized by their total population. Parameter estimation was performed using the bounded nonlinear least-squares solver implemented in $scipy.optimize$, with the trust-region reflective (trf) algorithm. The parameter bounds were \(0.001\leq a,\alpha,K_1,\beta,K_2,\gamma\leq1\) and \(0\leq\lambda\leq1\). To check the dependence on initial parameter values, 100 independent initial parameter sets were generated within these bounds. The parameters \(a,\alpha,K_1,\beta,K_2,\gamma\), were sampled using a log-uniform distribution, whereas \(\lambda\) was sampled from a uniform distribution over \([0,1]\). Each initial parameter set was independently optimized subject to the same bounds. 

The model equations were integrated using the \(LSODA\) method with relative and absolute tolerances of \(10^{-7}\) and \(10^{-9}\), respectively. For each fitted solution, the RMSE was calculated from the residuals between the model and experiment at the five time points. The solutions were ranked according to RMSE. 
The parameter set yielding the minimum RMSE was selected as the calibrated parameter set for subsequent analyses.

\subsection{Numerical Solutions of the PDE Model}
We employed method-of-lines (MOL) approach within a finite-difference framework in a one-dimensional domain \(x\in[0,70]\). The spatial domain was discretized using \(1401\) uniformly spaced grid points with \(\Delta x=0.05\), and the diffusion term for the migratory phenotype \(M\) was approximated using a second-order central-difference scheme with homogeneous Neumann boundary conditions imposed at \(x=0\) and \(x=70\). The resulting semi-discrete system of ordinary differential equations was integrated in time using a backward differentiation formula (BDF) over \(t\in[0,1000]\). The initial conditions were taken as
\(P(x,0)=0.4S(x), I(x,0)=0.3S(x), M(x,0)=0.3S(x)\)
where
\[
S(x)=\frac{1}{2}\left[1-\tanh\left(\frac{x-5}{0.30}\right)\right]
\]
is a smooth Heaviside-type initial tumor profile which ensure smooth transition of the tumor density from its interior value to zero.

\section{Acknowledgements}
This work was supported by grants from the Department of Science and Technology [Grant No. DST/INSPIRE/04/2020/001492] and Anusandhan National Research Foundation [Grant No. CRG/2023/006432] to Mubasher Rashid.


\bibliographystyle{unsrt}
\bibliography{mybibfile11}

@article{tumorhetro-1,
  title={Tumor heterogeneity: development, mechanisms, and therapeutic implications},
  author={Zhang, Jianhong and Li, Heng and Ru, Shuo and Feng, Hui and Guo, Junsong and Sun, Danlei and Xiang, Tingxiu and Xu, Daqian and Luo, Yang},
  journal={Signal Transduction and Targeted Therapy},
  volume={11},
  number={1},
  pages={271},
  year={2026},
  publisher={Nature Publishing Group UK, London}
}

@article{tumorhetro-2,
  title={The impact of phenotypic heterogeneity of tumour cells on treatment and relapse dynamics},
  author={Raatz, Michael and Shah, Saumil and Chitadze, Guranda and Br{\"u}ggemann, Monika and Traulsen, Arne},
  journal={PLoS Computational Biology},
  volume={17},
  number={2},
  pages={e1008702},
  year={2021},
  publisher={Public Library of Science, San Francisco, CA USA}
}

@article{tumorhetro-3,
  title={Heterogeneity in cancer: molecular mechanisms and therapeutic strategies},
  author={He, Yong-Lin and Niu, Liang and Ren, Yan-ming and Yuan, Guo-Qiang and Pan, Ya-Wen and Jin, Wei-Lin},
  journal={Signal Transduction and Targeted Therapy},
  volume={11},
  number={1},
  pages={402},
  year={2026},
  publisher={Nature Publishing Group UK, London}
}

@article{tumorhetro&spatialdata-informed-model,
  title={Mathematical dissection of tumor phenotypic heterogeneity in a spatial data-informed nonlocal reaction-diffusion model},
  author={Li, Fang and Li, Hui and Lin, Ling and Sun, Xiaoqiang},
  journal={Journal of Mathematical Biology},
  volume={92},
  number={4},
  pages={55},
  year={2026},
  publisher={Springer}
}

@article{phenoplast-1,
  title={Phenotypic plasticity and genetic control in colorectal cancer evolution},
  author={Househam, Jacob and Heide, Timon and Cresswell, George D and Spiteri, Inmaculada and Kimberley, Chris and Zapata, Luis and Lynn, Claire and James, Chela and Mossner, Maximilian and Fernandez-Mateos, Javier and others},
  journal={Nature},
  volume={611},
  number={7937},
  pages={744--753},
  year={2022},
  publisher={Nature Publishing Group UK, London}
}

@article{phenoplast-2,
  title={Challenges of small cell lung cancer heterogeneity and phenotypic plasticity},
  author={Simpson, Kathryn L and Rothwell, Dominic G and Blackhall, Fiona and Dive, Caroline},
  journal={Nature Reviews Cancer},
  volume={25},
  number={6},
  pages={447--462},
  year={2025},
  publisher={Nature Publishing Group UK, London}
}

@article{phenoplast-3,
  title={Cellular and molecular mechanisms of plasticity in cancer},
  author={Torborg, Stefan R and Li, Zhuxuan and Chan, Jason E and Tammela, Tuomas},
  journal={Trends in cancer},
  volume={8},
  number={9},
  pages={735--746},
  year={2022},
  publisher={Elsevier}
}

@article{EMT-1,
  title={Update on epithelial-mesenchymal plasticity in cancer progression},
  author={Fontana, Rosa and Mestre-Farrera, Aida and Yang, Jing},
  journal={Annual Review of Pathology: Mechanisms of Disease},
  volume={19},
  number={1},
  pages={133--156},
  year={2024},
  publisher={Annual Reviews}
}

@article{EMT-2,
  title={Varying susceptibility of subpopulations along the epithelial-mesenchymal spectrum to undergo EMT},
  author={Jain, Paras and Jolly, Mohit Kumar},
  journal={The FEBS Journal},
  year={2026},
  publisher={Wiley Online Library}
}

@article{emt-3,
  title={Network topology metrics explaining enrichment of hybrid epithelial/mesenchymal phenotypes in metastasis},
  author={Rashid, Mubasher and Hari, Kishore and Thampi, John and Santhosh, Nived Krishnan and Jolly, Mohit Kumar},
  journal={PLOS Computational Biology},
  volume={18},
  number={11},
  pages={e1010687},
  year={2022},
  publisher={Public Library of Science, San Francisco, CA USA}
}

@article{go-or-grow_review,
  title={Go-or-grow models in biology: a monster on a leash},
  author={Thiessen, Ryan and Conte, Martina and Stepien, Tracy L and Hillen, Thomas},
  journal={Journal of Mathematical Biology},
  volume={91},
  number={5},
  pages={58},
  year={2025},
  publisher={Springer}
}

@article{go-or-grow_RBaker,
  title={Travelling waves in a minimal go-or-grow model of cell invasion},
  author={Falc{\'o}, Carles and Crossley, Rebecca M and Baker, Ruth E},
  journal={Applied Mathematics Letters},
  volume={158},
  pages={109209},
  year={2024},
  publisher={Elsevier}
}

@article{go-or-grow_siam,
  title={Traveling waves of a go-or-grow model of glioma growth},
  author={Stepien, Tracy L and Rutter, Erica M and Kuang, Yang},
  journal={SIAM Journal on Applied Mathematics},
  volume={78},
  number={3},
  pages={1778--1801},
  year={2018},
  publisher={SIAM}
}

@article{Fisher-KPP,
  title={Slow travelling wave solutions of the nonlocal Fisher-KPP equation},
  author={Billingham, John},
  journal={Nonlinearity},
  volume={33},
  number={5},
  pages={2106--2142},
  year={2020},
  publisher={IOP Publishing}
}

@article{go-or-grow_Aisha,
  title={Traveling wave speed and profile of a “go or grow” glioblastoma multiforme model},
  author={Tursynkozha, Aisha and Kashkynbayev, Ardak and Shupeyeva, Bibinur and Rutter, Erica M and Kuang, Yang},
  journal={Communications in Nonlinear Science and Numerical Simulation},
  volume={118},
  pages={107008},
  year={2023},
  publisher={Elsevier}
}

@article{go-or-grow_helen,
  title={Travelling-wave analysis of a model of tumour invasion with degenerate, cross-dependent diffusion},
  author={Colson, Chlo{\'e} and S{\'a}nchez-Gardu{\~n}o, Faustino and Byrne, Helen M and Maini, Philip K and Lorenzi, Tommaso},
  journal={Proceedings. Mathematical, Physical, and Engineering Sciences},
  volume={477},
  number={2256},
  pages={20210593},
  year={2021}
}

@article{ECM-gopi,
  title={Traveling Wave Analysis of a Go-or-Grow Invasion Model with ECM-Regulated Phenotypic Switching},
  author={Sadhu, Gopinath and Jolly, Mohit Kumar and Maini, Philip K},
  journal={Physica D: Nonlinear Phenomena},
  pages={135332},
  year={2026},
  publisher={Elsevier}
}

@article{CC-inter-1,
  title={The matrix environmental and cell mechanical properties regulate cell migration and contribute to the invasive phenotype of cancer cells},
  author={Mierke, Claudia Tanja},
  journal={Reports on Progress in Physics},
  volume={82},
  number={6},
  pages={064602},
  year={2019},
  publisher={IOP Publishing}
}

@article{CC-inter-2,
  title={The role of the cell--cell interactions in cancer progression},
  author={Kami{\'n}ska, Katarzyna and Szczylik, Cezary and Bielecka, Zofia F and Bartnik, Ewa and Porta, Camillo and Lian, Fei and Czarnecka, Anna M},
  journal={Journal of cellular and molecular medicine},
  volume={19},
  number={2},
  pages={283--296},
  year={2015},
  publisher={Wiley Online Library}
}

@article{CC-inter-3,
  title={Deciphering cell--cell interactions and communication from gene expression},
  author={Armingol, Erick and Officer, Adam and Harismendy, Olivier and Lewis, Nathan E},
  journal={Nature Reviews Genetics},
  volume={22},
  number={2},
  pages={71--88},
  year={2021},
  publisher={Nature Publishing Group UK, London}
}

@article{CC-inter-4,
  title={Cell--cell contact interactions conditionally determine suppression and selection of the neoplastic phenotype},
  author={Rubin, Harry},
  journal={Proceedings of the National Academy of Sciences},
  volume={105},
  number={17},
  pages={6215--6221},
  year={2008},
  publisher={National Academy of Sciences}
}

@article{Cook-Data,
  title={Context specificity of the EMT transcriptional response},
  author={Cook, David P and Vanderhyden, Barbara C},
  journal={Nature communications},
  volume={11},
  number={1},
  pages={2142},
  year={2020},
  publisher={Nature Publishing Group UK, London}
}

@book{interlacing-theorem,
  title     = {Matrix Analysis},
  author    = {Horn, Roger A. and Johnson, Charles R.},
  edition   = {2nd},
  year      = {2012},
  publisher = {Cambridge University Press}
}

@article{yttersian2017oxygen,
  title={Oxygen-dependent regulation of tumor growth and metastasis in human breast cancer xenografts},
  author={Yttersian Sletta, Kristine and Tveitar{\aa}s, Maria K and Lu, Ning and Engelsen, Agnete ST and Reed, Rolf K and Garmann-Johnsen, Annette and Stuhr, Linda},
  journal={PloS One},
  volume={12},
  number={8},
  pages={e0183254},
  year={2017},
  publisher={Public Library of Science San Francisco, CA USA}
}

@article{riemann2019extracellular,
  title={Extracellular acidosis modulates the expression of epithelial-mesenchymal transition (EMT) markers and adhesion of epithelial and tumor cells},
  author={Riemann, Anne and Rauschner, Mandy and Gie{\ss}elmann, Marina and Reime, Sarah and Haupt, Verena and Thews, Oliver},
  journal={Neoplasia},
  volume={21},
  number={5},
  pages={450--458},
  year={2019},
  publisher={Elsevier}
}
\end{document}